\documentclass[11pt]{article}

\usepackage[a4paper,margin=1in,headheight=14pt]{geometry}
\usepackage[T1]{fontenc}
\usepackage[utf8]{inputenc}
\usepackage{lmodern}
\usepackage[british]{babel}
\usepackage{amsmath,amssymb,bm}
\usepackage[protrusion=true]{microtype}
\usepackage{graphicx}
\usepackage{booktabs,array,tabularx,threeparttable}
\usepackage[dvipsnames]{xcolor}
\usepackage[natbibapa]{apacite}
\usepackage[font=small,labelfont=bf,labelsep=period,justification=justified,singlelinecheck=false,skip=6pt]{caption}
\usepackage{placeins}
\usepackage{needspace}
\usepackage{enumitem}
\usepackage{fancyhdr}
\usepackage{xurl}
\usepackage[hidelinks]{hyperref}
\graphicspath{{figs/}}
\AtBeginDocument{%
  \def\doi#1{\url{https://doi.org/#1}}%
}
\setlist{itemsep=2pt,topsep=4pt,leftmargin=1.6em}
\newcommand{\fw}[1]{\textit{#1}}
\newcommand{\authornote}[1]{}
\hypersetup{pdftitle={Do provincial lines make regions or follow them? Evidence from Spain, France and Italy},
  pdfauthor={Alejandro Treny Ortega}}

\begin{document}
\thispagestyle{plain}
\begin{center}
{\LARGE\bfseries Do provincial lines make regions or follow them?\\[2pt]
Evidence from Spain, France and Italy\par}
\vspace{10pt}
{\large Alejandro Treny Ortega\par}
\vspace{2pt}
University College London, London, UK\\
ORCID: \href{https://orcid.org/0009-0006-5270-0481}{0009-0006-5270-0481}\\
\href{mailto:alejandro.ortega.26@ucl.ac.uk}{alejandro.ortega.26@ucl.ac.uk}\\[4pt]
{\small Preprint submitted to \textit{Regional Studies}. Replication package: \url{https://doi.org/10.5281/zenodo.24587173}}
\end{center}

\begin{abstract}
Provincial boundaries mark gaps in daily travel. At equal travel time, flows across current lines are 57--65 per 100 comparable same-side flows in Spain (mobile-phone trips) and 58--71 in France (census commuting; 61--69 without \^{I}le-de-France), including lines through a single eighteenth-century district. In Italy, weaker commuting ties preceded the lines introduced in 1995 and 2009. Across 16 new lines, commuting fell by about 7\% on average after reform, while the pooled fit shows no clear change. Where provincial lines split a functional area, planners should examine cross-boundary links together.

\end{abstract}



\vspace{6pt}

\section{Introduction}\label{sec:intro}

Governments plan transport, health care and labour-market policy inside administrative units, often treating them as the regions in which people live. Whether those units describe daily life or only the map of the state is rarely clear. Azuqueca de Henares, a town of about 35,000 people on the road from Madrid to Guadalajara, shows the problem. Two nearby towns of similar size lie 11 minutes away by road (Alovera) and 14 minutes away (Meco, on the Madrid side). On an average working day in 2024, the Spanish transport ministry's mobile-phone estimates count about 16,200 trips in both directions between Azuqueca and Alovera, and 6,800 between Azuqueca and Meco, the larger of the two. Azuqueca and Alovera are in the province of Guadalajara; Meco is in the province of Madrid.

That line has not always been there. In 1789 the three towns belonged to one district, the \fw{partido} of Guadalajara. The provincial division of 1822 already placed Azuqueca and Meco on opposite sides \citep[pp.~21--22]{ortegogil}, and the present line still runs through that historical district. The gap in trips could be the work of the line. It could equally be older: the line may have been drawn where the towns already had little to do with each other. Do provincial lines still mark gaps in daily travel at comparable travel times and, where the timing can be observed, did the gap come before the line?

The order of events matters for policy. Provinces were drawn to collect taxes and run courts, but they now also organise hospitals, schools, buses and statistics, while the functional regions built from commuting rarely match them \citep{casadodiaz2000, meekes2023, halas2024}. Knowing whether a travel gap predates a boundary helps planners judge what to look for when the map changes.

That borders leave a mark on flows is well established, between countries \citep{mccallum1995} and within them \citep{wolf2000, persyn2016}. Some borders still show up long after they were erased \citep{wolf2005, nitsch2013, becker2016, fritsch2024}, and communities detected from calls or visits tend to stop at administrative lines \citep{ratti2010, sobolevsky2013}. This work usually observes the gap once the line is in place, when a line that created the gap and a line drawn along an existing division look the same.

The paper contributes to work on functional regions and internal borders by bringing two kinds of evidence to this problem. Historical maps show whether current travel gaps track older boundaries in Spain and France. Italian censuses show whether gaps existed before selected lines were drawn. Spain in 1833 and France in 1790 replaced older maps of districts that can still be placed on today's map, so the lines now in use have different pasts. Some follow a boundary that already existed in 1789; others run through a single 1789 district, as the line between Azuqueca and Meco does. Some 1789 boundaries, in turn, were dropped and now lie inside one province. Italy created new provinces that became operative in 1995, 2005 and 2009, and its censuses record commuting between the same towns before and after each line was drawn. Every result is reported in one unit: for every 100 trips between comparable places on the same side of a line, how many cross it at the same travel time. A value of 100 means no gap.

Lines in use carry 57 to 65 trips for every 100 in Spain and 58 to 71 in France (61 to 69 outside \^{I}le-de-France). Lines through a single 1789 district are no exception, at 65 in Spain and 66 in France (69 outside \^{I}le-de-France). Older Spanish boundaries now within one province, and French boundaries that were \fw{d{\'e}partement} lines neither in 1790 nor today, carry 92 to 96. In Italy, places that the 1995 and 2009 lines would later separate already exchanged only 54 and 81 commuters for every 100 in 1991. After the reforms, commuting across the 16 new lines fell by about 7\% on average relative to links that stayed on one side, while a pooled estimate, in which links with more commuters weigh more, shows no clear change. Inside functional urban areas, which are built from commuting, lines in use still carry 59 to 74 for every 100.

Spain and France show how today's gaps vary with a boundary's history; their estimates describe how places on either side of a line differ today, not what drawing the line did. The Italian censuses show which gaps preceded the reforms. Section~\ref{sec:lit} reviews the literature and the three redraws, Section~\ref{sec:data} sets out the data and design, Section~\ref{sec:results} presents the results, and Sections~\ref{sec:discussion} and~\ref{sec:conclusion} discuss them and their policy implications.

\section{Administrative boundaries and functional regions}\label{sec:lit}

\subsection{Why administrative and functional regions diverge}

Regional science has long distinguished between the regions a state draws and the regions people make by moving around. Functional regions and local labour markets are built from commuting, by grouping places that exchange more workers with each other than with anywhere else \citep{casadodiaz2000, martinezbernabeu2022}. Their edges move as transport, housing and work change, and the same method yields distinct regions across years and types of flow \citep{halas2024}. Administrative units, by contrast, stay put for decades or centuries, so the two maps drift apart. The choice between them is not neutral. Estimates of the urban wage premium change when the same data are grouped by administrative units instead of labour markets \citep{meekes2023}. Regions built from the commuting of different worker groups also tell contrasting stories about productivity \citep{hincks2025}. Most of this work treats the administrative map as given and asks how far the functional map departs from it. The question here runs the other way: whether the administrative map helps to make the functional one. Boundaries are not only lines on a map but institutions, reproduced through the practices that are organised on each side of them \citep{paasi1999}, which is why that question has an empirical answer.

Border studies approach the problem from the flows themselves. Trade falls sharply at national borders, by far more than distance and economic size would predict \citep{mccallum1995, anderson2003}. It also falls at lines inside a country: between US states \citep{wolf2000}, Spanish autonomous communities \citep{gilpareja2005} and French and German regions \citep{helble2007}. Commuting shows the same pattern. Across Belgium's regional borders it is lower than predicted by a gravity model, which explains flows by size and distance \citep{persyn2016}. In the United States, people are less likely to move or commute to another state than to an equally distant place in their own \citep{wilson2026}. Mobile-phone data have made the pattern visible at a much finer grain. When places are grouped only by calls or travel, the resulting communities in Britain and elsewhere tend to stop at administrative lines \citep{ratti2010, sobolevsky2013, thiemann2010}. In China, several tiers of boundary leave a mark on daily movement at once \citep{yu2025}. Mobility traced from geotagged social-media data shows that even the internal borders of the Schengen area, open by design, still separate the places people move between \citep{jarv2026}. Internal lines deserve the same attention as international ones: they carry no customs or currency, yet they decide which authority runs the buses, schools and hospitals that daily trips depend on.

Historical studies follow lines after they vanish. Trade across the former border between East and West Germany remained low for years after reunification \citep{nitsch2013}. The borders of partitioned Poland marked trade in the interwar years \citep{wolf2005} and still mark attitudes and institutions today \citep{grosfeld2015, becker2016}. The division and reunification of Berlin show the other side: a line drawn through an integrated city reorganised economic activity around it, and its removal partly reversed that \citep{ahlfeldt2015}. Older frontiers, from the Roman \fw{limes} \citep{fritsch2024} to the medieval frontier of the Spanish Reconquest \citep{otoperalias2016, otoperalias2017}, remain associated with differences in entrepreneurship, development and inequality centuries later. Boundaries drawn with little regard for local conditions can likewise predict later economic outcomes \citep{dell2010, michalopoulos2016}.

Studies of functional regions establish where commuting ties are strongest. Border studies identify weaker links across administrative lines. Historical studies show that some spatial divisions persist after the institutions that marked them have changed. Contemporary flows alone leave the sequence of boundary drawing and separation open, and many administrative lines were drawn along existing divisions. Telling the two apart needs lines with different pasts in the same data and, ideally, flows observed before and after a line is drawn.

\subsection{Three redraws}

Spain, France and Italy each redrew their internal map at a known date, and each offers a different comparison. Provinces in Spain and Italy and \fw{d{\'e}partements} in France sit below the regional tier (the autonomous communities in Spain, the \fw{r{\'e}gions} and \fw{regioni} elsewhere) and above the municipalities. In 1789 Spain was divided into provinces and \fw{intendencias} of very unequal size and, below them, into hundreds of \fw{partidos}. These districts are recorded in the census of that year, the \textit{Nomencl{\'a}tor de Floridablanca} \citep{scuam1789}. The liberal reform of 1822 drew a new map of more evenly sized provinces \citep{cortes1822}. Abolished a year later, it was largely restored by the decree of 1833, which established 49 provinces and laid the basis of the current map \citep{gazeta1833, burgueno1996}. Measured against the 1789 map, some current lines follow old provincial boundaries, others follow the edges of \fw{partidos} and others run through a single \fw{partido}. Some old boundaries were dropped and now lie inside a province. Lines of the second and third kind need not date from 1833. The boundary between Azuqueca and Meco already appears in the division of 1822, and a prefecture boundary of 1810 passed north of Meco \citep[pp.~16, 21--22]{ortegogil}. Provinces have since kept their own councils, courts and many public services \citep{garridolopez2000, tajaduratejada2019}.

France made a similar break in 1790, when the \fw{d{\'e}partements} replaced the overlapping districts of the old regime, among them the fiscal \fw{g{\'e}n{\'e}ralit{\'e}s} and the judicial \fw{bailliages} \citep{gay2024atlas, chambru2020}. Unlike Spain, France kept redrawing at the margins: \fw{d{\'e}partements} were split, created or moved after 1790, and the region around Paris was reorganised in 1964--1968. This adds lines drawn after 1790, and 1790 lines that were later dropped.

Italy offers what the other two cannot. Between 1992 and 2004 it created 15 new provinces in three waves, operative in 1995, 2005 and 2009, which produced 16 new provincial lines. Its population censuses of 1991, 2001 and 2011 record commuting between every pair of communes \citep{istat2011pendolarismo}. The Spanish and French maps identify older boundaries and later changes. Italy also supplies commuting for the same pairs before and after the reforms.

\section{Data and design}\label{sec:data}

\subsection{Flows}

The three countries measure movement differently: weekday trips of all purposes in Spain, and home-to-work commuting in France and Italy (Table~\ref{tab:table1}). For Spain I use the mobility study of the Spanish transport ministry, which estimates trips between municipal zones from the anonymised records of one mobile-phone operator and expands them to the resident population \citep{mitma2024}. I sum the published trips between each pair of zones over the 97 available Tuesdays to Thursdays of February--June and September--November 2024, leaving out national holidays and Easter. Dividing by 97 makes a day without a recorded trip count as zero. The ministry merges some small municipalities into one zone. Of 2,435 mainland zones, 1,714 can be placed in a 1789 province and 1,321 in a 1789 \fw{partido}; their 108,930 pairs within 90 minutes by road form the sample, and 108,924 enter the model. The Spanish census of 2021 gives an independent count of work commuting between municipalities, built from social-security and tax registers that record the place of work but not teleworking \citep{ine2021methods, tgssccc}.

For France I use the commuting file of the 2022 census, which records flows of employed people between their communes of residence and work \citep{insee2022mobpro}. The sample is the 1,803,470 pairs within 50 km in a straight line of mainland communes, without Corsica, that have at least 1,000 residents and a mapped history; 1,800,659 pairs, between 9,441 communes, enter the model. For Italy I use the commuting matrices of the 1991, 2001 and 2011 censuses, harmonised to communes with constant boundaries, for pairs within 50 km \citep{istat2011pendolarismo}. The measured Italian flows end in 2011.

Travel time is estimated car time, not observed travel. In Spain and France I compute it on OpenStreetMap road networks extracted in November 2026, routing between population-weighted zone centres in Spain and commune centres in France with speeds calibrated to the OSRM car profile. In Italy it comes from the road matrix that ISTAT built with TomTom data \citep{istat2023distanze}, with 1.45 minutes per straight-line kilometre for the few pairs it lacks. The models are estimated with pyfixest \citep{pyfixest}. Section S9 in the supplemental data online lists every release, access route and licence, and the code and derived road travel-time matrices are archived with a DOI.

\begin{table}[!b]
\centering
\begin{threeparttable}
\caption{Data and samples}
\label{tab:table1}
\small

\renewcommand{\arraystretch}{1.2}
\begin{tabular}{>{\raggedright\arraybackslash}p{2.4cm}>{\raggedright\arraybackslash}p{4.1cm}>{\raggedright\arraybackslash}p{4.1cm}>{\raggedright\arraybackslash}p{3.6cm}}
\toprule
 & Spain & France & Italy \\
\midrule
Flows & Weekday trips of any purpose, mobile-phone records (MITMA) & Home-to-work commuting, census (INSEE MOBPRO) & Home-to-work commuting, census (ISTAT) \\
\addlinespace[0.35em]
Year(s) & 2024 (Tue--Thu, 97 days) & 2022 & 1991, 2001, 2011 \\
\addlinespace[0.35em]
Places & 1,321 mainland municipal zones with a mapped 1789 \textit{partido} & 9,441 mainland communes (without Corsica) with at least 1,000 residents & 7,886 communes in 1991, 7,882 in the panel; constant boundaries \\
\addlinespace[0.35em]
Pairs & Up to 90 min by road & Within 50 km straight-line distance & Within 50 km straight-line distance \\
\addlinespace[0.35em]
Observations in model & 108,924 directed pairs & 1,800,659 directed pairs & 2,083,272 directed pairs (1991); 1,045,084 pair-years (panel) \\
\addlinespace[0.35em]
Historical map & 1789 Floridablanca provinces and \textit{partidos}; current provinces & 1789 \textit{généralités} and \textit{bailliages}; 1790 \textit{départements} & Provinces before and after 1995, 2005 and 2009 \\
\addlinespace[0.35em]
Travel time & Car, OpenStreetMap network; 2-minute bands & Car, OpenStreetMap network; 2-minute bands & Car, ISTAT--TomTom matrix; 5-minute bands (by year in the panel) \\
\addlinespace[0.35em]
Design & Cross-section & Cross-section & Cross-section (1991) and panel (1991--2011) \\
\bottomrule
\end{tabular}
\begin{tablenotes}[flushleft]
\footnotesize
\item \textit{Note:} MITMA: Spanish transport ministry mobility study; INSEE MOBPRO and ISTAT: French and Italian census commuting files. Cross-sections include pairs with no flow; the panel keeps pairs with commuting in at least one census year. Releases of flows and travel times: Section S9 in the supplemental data online.
\end{tablenotes}
\end{threeparttable}
\end{table}

\subsection{Kinds of line}

The design rests on placing the historical districts on today's map. I assign each Spanish municipality to its 1789 province and \fw{partido}, or an equivalent district such as a \fw{corregimiento}, from the \textit{Nomencl{\'a}tor de Floridablanca} \citep{scuam1789}. A municipality recorded in several districts takes the one with most of its settlements, and catch-all entries such as exempt towns are left out. A merged zone is kept only when all its municipalities fall in one district of its 1789 province. Each French commune is assigned to its 1789 \fw{g{\'e}n{\'e}ralit{\'e}} and \fw{bailliage} \citep{gay2024atlas} and to its 1790 \fw{d{\'e}partement} \citep{chambru2020}. The Spanish records cover mainland Spain except Galicia and Catalonia, and \fw{partidos} can be assigned to 77\% of the zones that have a 1789 province; the French layers cover more than 97\% of mainland communes.

\begin{figure}[!htbp]
\centering
\includegraphics[width=\textwidth]{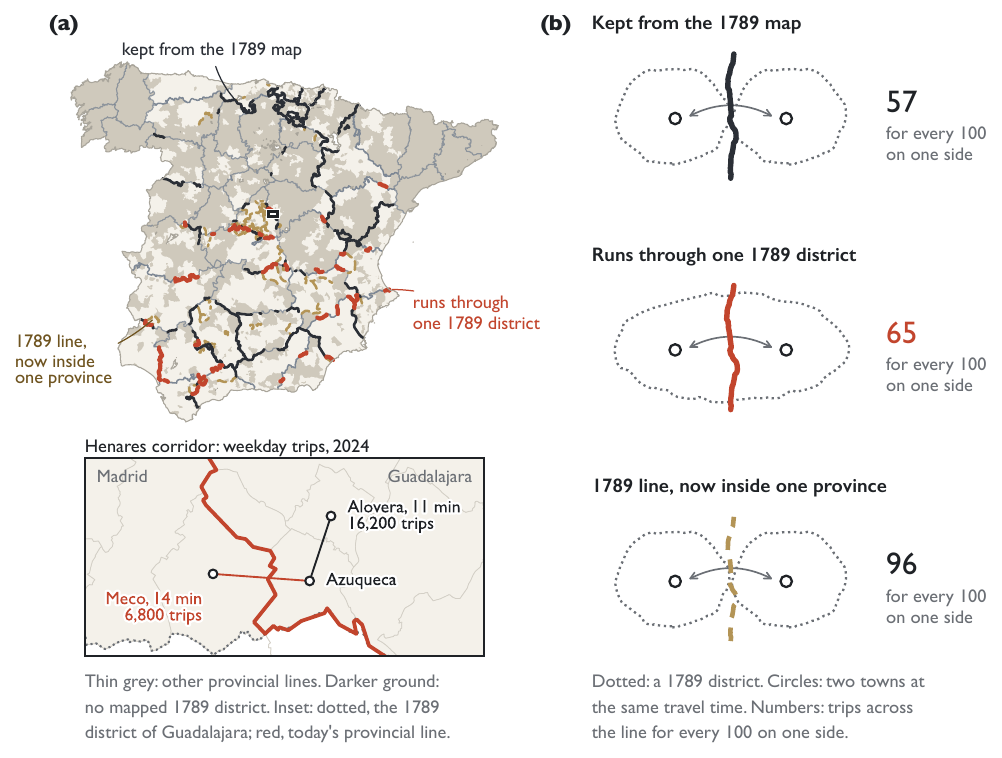}
\caption{Spanish provincial lines by their status in 1789.\newline
\textit{Note:} (a) Lines on today's municipal zones; lighter ground marks zones with a mapped 1789 \fw{partido}. Inset: the Henares corridor, with mean weekday trips in both directions in 2024 and road travel time. (b) Three of the comparison classes of Table~\ref{tab:table2}.\newline
\textit{Source:} MITMA mobility study 2024; \textit{Nomencl{\'a}tor de Floridablanca} (SCUAM, CC BY-SA); author's calculations.}
\label{fig:design}
\end{figure}

Pairs are classified by whether their two ends share a unit on each map. Two towns in the same mapped 1789 district that now sit in different provinces, like Azuqueca and Meco, lie across a current provincial boundary within one 1789 district: a \textit{line through one district}. Two towns whose 1789 districts were in different provinces, and still are, lie across an \textit{old line}; if their districts were in one 1789 province, the current line follows an older district edge. Two towns in different 1789 provinces that now share one province lie across a \textit{retired line}. Two towns separated only by a 1789 district edge, in one province in 1789 and today, form a separate class. The Spanish classes compare the 1789 map with today's and do not date the drawing of each line. Every kind of line is compared with one reference group: pairs that share a current province and every mapped historical unit, in the same band of travel time. Figure~\ref{fig:design} maps the Spanish lines. In France the 1789 \fw{g{\'e}n{\'e}ralit{\'e}s} play the part of the old provinces and the \fw{bailliages} that of the districts, and the reference pairs also share a 1790 \fw{d{\'e}partement}. Because the French map kept changing after 1790, the same logic yields eleven kinds of line, including lines drawn after 1790 and 1790 lines absent from the current map (Table S2 in the supplemental data online).

\subsection{Model}

For Spain and France, the expected flow from place $o$ to place $d$ is
\begin{equation}
\mathrm{E}[F_{od}] = \exp\Big(\alpha_o + \gamma_d + \delta_{b(od)} + \sum_k \beta_k\, L^k_{od} + \mathbf{x}_{od}'\boldsymbol{\theta}\Big),
\label{eq:gravity}
\end{equation}
where $\alpha_o$ and $\gamma_d$ give each origin and destination its own baseline flow, reflecting its size, jobs and position in the network. The term $\delta_{b(od)}$ is a separate effect for each 2-minute band of road travel time; in Spain these band effects also differ by the number of municipalities merged into the two zones. The indicators $L^k_{od}$ mark the kind of line, if any, that separates the two places.

The quantity $100\exp(\beta_k)$ then gives the trips that cross a line of kind $k$ for every 100 between reference pairs, with the same origin and destination effects and travel-time band. In Spain the controls $\mathbf{x}_{od}$ are whether the two places share an autonomous community, the regional tier that runs health and education, and their summed area, smaller population and change of official language. They also include climb, ruggedness, elevation difference and river crossings along the straight line between the two places. In France they are whether the two places share a \fw{r{\'e}gion}, their summed area and the smaller population. The model is estimated by Poisson pseudo-maximum likelihood (PPML), which is consistent for this conditional mean, keeps pairs with no flow and weighs pairs with larger expected flows more \citep{silva2006, head2014}.

For Italy the same idea is applied to a panel of census years $t$:
\begin{equation}
\mathrm{E}[F_{odt}] = \exp\Big(\mu_{od} + \alpha_{ot} + \gamma_{dt} + \delta_{b(od),t} + \sum_j \beta_j\, N^j_{od}\,P_{jt}\Big),
\label{eq:panel}
\end{equation}
where $\mu_{od}$ is an effect for each directed pair of communes. It absorbs every fixed trait of the pair, such as how weakly the pair was connected before any new line. The terms $\alpha_{ot}$ and $\gamma_{dt}$ are origin-by-year and destination-by-year effects, and $\delta_{b(od),t}$ gives each 5-minute band of travel time its own effect in each year. The indicator $N^j_{od}$ marks pairs that the new line $j$ separates. The indicator $P_{jt}$ marks the census years after the line became operative: 2001 and 2011 for the lines of 1995, and 2011 for those of 2005 and 2009.

The quantity $100\exp(\beta_j)$ is then post-reform commuting across line $j$ for every 100 expected from the change among pairs that stayed on the same side. The 16 new lines and three other territorial changes enter one joint fit, each with its own coefficient. I combine the 16 line coefficients with a random-effects average that lets the change differ from line to line. One pooled coefficient for all treated links, in which links with more commuters weigh more, is the alternative summary. A 1991 cross-section with origin and destination effects, 5-minute bands, a 1991 region indicator, summed area and the smaller 1991 population measures how much the future lines already separated before they existed. For the lines of 2005 and 2009, which have two pre-reform censuses, a pre-trend test checks inside each parent province whether commuting across the future line changed between 1991 and 2001.

\subsection{Inference and benchmarks}

Flows that share a place are not independent. Confidence intervals for Spain and France therefore allow any two pairs with a place in common to be correlated: dyadic standard errors \citep{fafchamps2007, aronow2015}. In Spain, clustering two-way by origin and destination zone or province leads to the same conclusions (Table S1 in the supplemental data online). In France, clustering by origin and destination \fw{d{\'e}partement} gives an interval of 61--73 for the main estimate at lines through one \fw{bailliage}, against 63--70 (Table S3). Italian intervals are clustered two-way by origin and destination commune.

Pairs that share no place can still be correlated when they straddle the same stretch of border, and in Spain the residuals of neighbouring pairs have a correlation of about 0.2. The observed gaps are therefore also set against gaps across synthetic partitions, estimated in the same way. In Spain these are 200 random partitions of the same \fw{partidos} that keep the number of zones assigned to each part, built from contiguous zones where possible. In France they are 220 copies of the \fw{d{\'e}partement} map, rotated and shifted at random, on communes of at least 2,000 residents within 60 km with straight-line distance bands. The real lines give 65 in this sample. For the Sardinian lines of 2005 they are 200 random straight lines through one to three unchanged Italian provinces, kept when they separate 0.6 to 1.6 times as many pairs with census work commuting as the real lines. For the eight lines of 1995, each of 50 unchanged provinces is split between two centres: its most populous commune in 1991 and the largest commune of at least 10,000 residents 15 km or more away. Each commune joins the nearer centre, and commuting is tracked across the resulting cut. Each benchmark reports how many of the $n$ synthetic lines, $k$, are as low as the real one, with the empirical tail share $p=(k+1)/(n+1)$; when none is as low, $p$ is given as a bound. These benchmarks are descriptive rather than formal tests.

The supplemental data online contains alternative inference and samples (Tables S1--S4), line-level Italian results (Table S5), further analyses of functional areas, removed boundaries and variation between borders (Tables S6--S8), and the inventory of data and software (Section S9).

\section{Results}\label{sec:results}

\subsection{Lines in use and lines retired}

\begin{figure}[!htbp]
\centering
\includegraphics[width=0.86\textwidth]{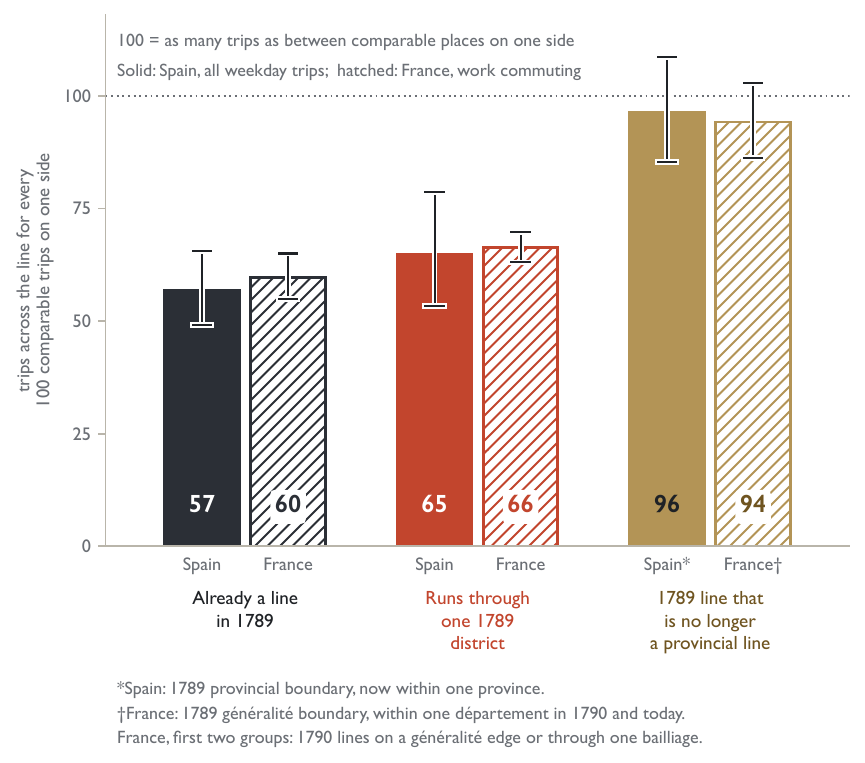}
\caption{Flows across current and older lines in Spain and France.\newline
\textit{Note:} Weekday trips (Spain) and work commuters (France) across the line for every 100 comparable ones on one side, in 2-minute bands of road time, with 95\% dyadic confidence intervals. Outside \^{I}le-de-France the French bars are 62, 69 and 95.\newline
\textit{Sources:} MITMA 2024; INSEE 2022; author's calculations.}
\label{fig:columns}
\end{figure}

In both countries, current provincial lines mark large gaps whatever their 1789 status (Figure~\ref{fig:columns}, Table~\ref{tab:table2}). Older Spanish boundaries, and French 1789 boundaries that are \fw{d{\'e}partement} lines in neither 1790 nor today, mark small ones. In Spain, lines that were already provincial boundaries in 1789 carry 57 trips for every 100 between comparable places on the same side, and lines on the edge of a 1789 \fw{partido} carry 59. Lines through a single \fw{partido}, the comparison closest to the question, carry 65 (95\% CI 53--79). A current line with no mapped 1789 boundary behind it thus marks almost as wide a gap as one that was already a provincial boundary in 1789. The estimate is 63 (49--82) for such links that also lie within one autonomous community. Older Spanish boundaries now within one province give 93 to 96: a former provincial line carries 96 for every 100 (85--109), and a \fw{partido} edge that is not a provincial line today carries 93 (84--102).

France, measured with a different source and only the journey to work, shows the same split between lines in use and older lines. Commuting across 1790 lines that follow a 1789 \fw{g{\'e}n{\'e}ralit{\'e}} line is 60 for every 100 (62 outside \^{I}le-de-France), and across those following a \fw{bailliage} edge, 58 (61). Across 1790 lines drawn through a single \fw{bailliage} it is 66 (63--70), or 69 (65--73) once \^{I}le-de-France, an endpoint of 63\% of the pairs in this class, is left out. Lines drawn after 1790, many during the 1960s reorganisation of the Paris region, carry 59 to 71 commuters for every 100 (61 to 67 outside \^{I}le-de-France), overlapping the 1790 lines still in use. French boundaries that were \fw{d{\'e}partement} lines in neither 1790 nor the current map give 92 to 94 (92 to 95 outside \^{I}le-de-France). Estimates for the 1790 \fw{d{\'e}partement} lines absent from the current map, with 9,572 pairs, range from 79 to 104, or 98 to 116 outside \^{I}le-de-France. (Table S2).

\begin{table}[!htbp]
\centering
\begin{threeparttable}
\caption{Flows across provincial lines in Spain and France, by what each line was in 1789}
\label{tab:table2}
\small

\setlength{\tabcolsep}{4.5pt}
\renewcommand{\arraystretch}{1.1}
\begin{tabular}{@{}>{\raggedright\arraybackslash}p{5.3cm}cccccc@{}}
\toprule
 & \multicolumn{2}{c}{Spain} & \multicolumn{2}{c}{France} & \multicolumn{2}{c}{\begin{tabular}[b]{@{}c@{}}France excl.\\ Île-de-France\end{tabular}} \\
\cmidrule(lr){2-3}\cmidrule(lr){4-5}\cmidrule(lr){6-7}
 & $\beta$ & per 100 & $\beta$ & per 100 & $\beta$ & per 100 \\
\midrule
\multicolumn{7}{@{}l}{\textit{In use}} \\
\addlinespace[0.15em]
\hangindent=1em\hspace*{1em}Already a provincial line in 1789 & $-$0.565$^{***}$ & 57 & $-$0.515$^{***}$ & 60 & $-$0.486$^{***}$ & 62 \\
 & (0.074) &  & (0.043) &  & (0.044) &  \\
\addlinespace[0.35em]
\hangindent=1em\hspace*{1em}On a 1789 district line & $-$0.530$^{***}$ & 59 & $-$0.536$^{***}$ & 58 & $-$0.486$^{***}$ & 61 \\
 & (0.114) &  & (0.025) &  & (0.028) &  \\
\addlinespace[0.35em]
\hangindent=1em\hspace*{1em}Through one 1789 district & $-$0.434$^{***}$ & 65 & $-$0.410$^{***}$ & 66 & $-$0.376$^{***}$ & 69 \\
 & (0.099) &  & (0.026) &  & (0.030) &  \\
\addlinespace[0.35em]
\hangindent=1em\hspace*{1em}France only: post-1790 line through one 1790 \textit{département} and one 1789 \textit{bailliage} & --- & --- & $-$0.347$^{***}$ & 71 & $-$0.408$^{***}$ & 67 \\
 &  &  & (0.043) &  & (0.048) &  \\
\addlinespace[0.6em]
\multicolumn{7}{@{}l}{\textit{No longer in use}} \\
\addlinespace[0.15em]
\hangindent=1em\hspace*{1em}Former 1789 provincial line & $-$0.037\phantom{$^{***}$} & 96 & $-$0.059\phantom{$^{***}$} & 94 & $-$0.053\phantom{$^{***}$} & 95 \\
 & (0.062) &  & (0.045) &  & (0.048) &  \\
\addlinespace[0.35em]
\hangindent=1em\hspace*{1em}Former 1789 district line & $-$0.077\phantom{$^{***}$} & 93 & $-$0.083$^{***}$ & 92 & $-$0.083$^{***}$ & 92 \\
 & (0.048) &  & (0.013) &  & (0.014) &  \\
\midrule
Directed pairs & \multicolumn{2}{c}{108,924} & \multicolumn{2}{c}{1,800,659} & \multicolumn{2}{c}{1,384,077} \\
Fixed effects & \multicolumn{2}{c}{origin, destination} & \multicolumn{2}{c}{origin, destination} & \multicolumn{2}{c}{origin, destination} \\
Road travel-time bands & \multicolumn{2}{c}{2 min} & \multicolumn{2}{c}{2 min} & \multicolumn{2}{c}{2 min} \\
\bottomrule
\end{tabular}
\begin{tablenotes}[flushleft]
\footnotesize
\item \textit{Note:} Poisson pseudo-maximum likelihood (PPML) estimates; dyadic standard errors in parentheses. ‘Per 100’ is $100\exp(\beta)$: flows across the line for every 100 among reference-group pairs in the same travel-time band (Section 3.2). France: provincial line = 1789 \textit{généralité} edge; district line = \textit{bailliage} edge; other lines in use are 1790 \textit{département} lines. Six of eleven French classes shown (all in Table S2). $^{*}$\textit{p} < 0.10, $^{**}$\textit{p} < 0.05, $^{***}$\textit{p} < 0.01.
\end{tablenotes}
\end{threeparttable}
\end{table}

\subsection{Could any line do this?}

\begin{figure}[p] %
\centering
\includegraphics[width=0.9\textwidth]{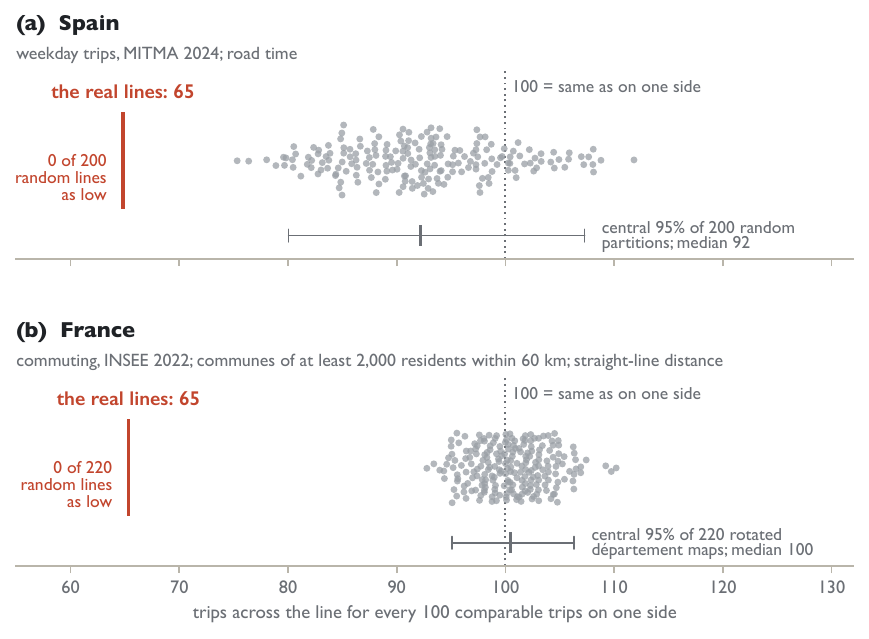}
\caption{Observed and synthetic boundary gaps in Spain and France.\newline
\textit{Note:} Grey dots: (a) 200 random partitions of the 1789 \fw{partidos}; (b) 220 rotated and shifted \fw{d{\'e}partement} maps, on communes of at least 2,000 residents at equal straight-line distance. Bars: median and central 95\% of the draws. Red: the real lines.\newline
\textit{Sources:} MITMA 2024; INSEE 2022; author's calculations.}
\label{fig:placebos}
\end{figure}

The observed gaps are set against gaps across synthetic partitions (Figure~\ref{fig:placebos}). In Spain, 200 random partitions of the same \fw{partidos} carry a median of 92 trips for every 100 (central 95\%: 80--108), against 65 for the real lines. In France, 220 rotated and shifted \fw{d{\'e}partement} maps give a median of 100 (central 95\%: 95--107), against 65 for the real lines in that sample. None of the 200 Spanish partitions and none of the 220 French maps gave a gap as large as the observed one in its sample ($p<0.01$ in both). Matching real and random pairs by support gives the same result.

\begin{table}[p]
\centering
\begin{threeparttable}
\caption{Robustness of the gap at lines through one historical district}
\label{tab:table3}
\small

\renewcommand{\arraystretch}{1.2}
\begin{tabular}{lcc}
\toprule
 & per 100 & 95\% interval \\
\midrule
\multicolumn{3}{@{}l}{\textit{Spain: current line through one 1789 \textit{partido}}} \\
\addlinespace[0.15em]
\hangindent=1em\hspace*{1em}Weekday trips (MITMA 2024), main estimate & 65 & [53, 79] \\
\hangindent=1em\hspace*{1em}Work commuting only (INE census 2021) & 48 & [41, 57] \\
\hangindent=1em\hspace*{1em}Median of 200 random partitions of the same \textit{partidos} & 92 & [80, 108]$^{\dagger}$ \\
\addlinespace[0.6em]
\multicolumn{3}{@{}l}{\textit{France: 1790 line still in use, drawn through one 1789 \textit{bailliage}}} \\
\addlinespace[0.15em]
\hangindent=1em\hspace*{1em}Road time, 2-min bands (main) & 66 & [63, 70] \\
\hangindent=1em\hspace*{1em}Same, without Île-de-France & 69 & [65, 73] \\
\hangindent=1em\hspace*{1em}Road time, 5-min bands & 64 & [61, 67] \\
\hangindent=1em\hspace*{1em}Road time + straight-line distance, terrain and rivers & 71 & [67, 75] \\
\hangindent=1em\hspace*{1em}Straight-line distance, 2-km bands & 67 & [63, 71] \\
\addlinespace[0.6em]
\multicolumn{3}{@{}l}{\textit{France: random-map sample (communes $\geq$ 2,000 residents, $\leq$ 60 km, straight-line distance)}} \\
\addlinespace[0.15em]
\hangindent=1em\hspace*{1em}Real lines in this sample & 65 & --- \\
\hangindent=1em\hspace*{1em}Median of 220 rotated and shifted \textit{département} maps & 100 & [95, 107]$^{\dagger}$ \\
\bottomrule
\end{tabular}
\begin{tablenotes}[flushleft]
\footnotesize
\item \textit{Note:} Flow across the line for every 100 comparable same-side flows; brackets give 95\% confidence intervals from dyadic standard errors. $^{\dagger}$Middle 95\% of the synthetic draws, not a confidence interval. Further checks: Tables S1--S4 in the supplemental data online.
\end{tablenotes}
\end{threeparttable}
\end{table}

The gap at lines through a single district also holds when it is measured in other ways (Table~\ref{tab:table3}). The Spanish census of 2021 records 48 work commuters across such lines for every 100 on one side (41--57), against 65 for the 2024 mobile-phone trips; the year, source and outcome all differ. Assigning two commuters to zero census cells with more than five mobile-phone trips gives 51. Leaving out the line between Huelva and Seville, which holds the largest share of pairs in this class, gives 53 (Table S4). In France, the estimate moves between 64 and 71 with 5-minute bands, with straight-line distance, terrain and rivers added, and with straight-line distance in place of road time, and between 67 and 71 without \^{I}le-de-France (Table S3).

\subsection{Italy: before and after}

\begin{figure}[!htbp]
\centering
\includegraphics[width=\textwidth]{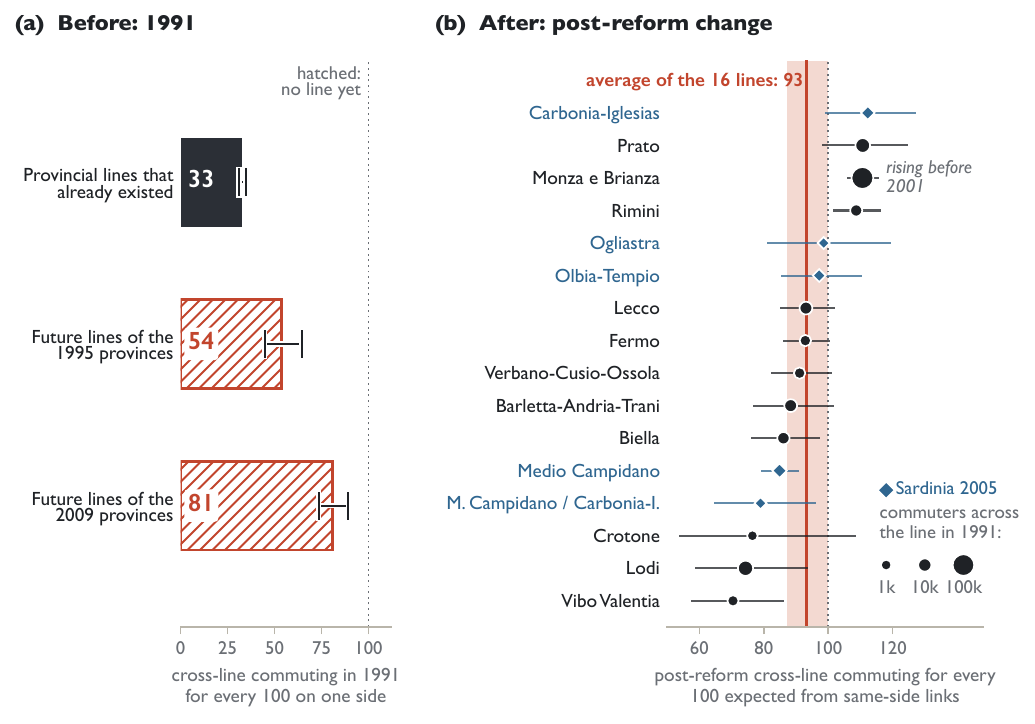}
\caption{Commuting across Italy's new provincial lines before and after reform.\newline
\textit{Note:} (a) Commuting in 1991 for every 100 comparable commuters on one side. (b) Post-reform commuting for every 100 expected from the change among same-side pairs, with 95\% intervals clustered by commune. Band: random-effects average; diamonds: Sardinia 2005; dot size: commuters across the line in 1991.\newline
\textit{Source:} ISTAT census commuting; author's calculations.}
\label{fig:italy}
\end{figure}

Italy shows whether the gap was there before the line (Figure~\ref{fig:italy}, Table~\ref{tab:table4}). In 1991, the long-established provincial lines carried 33 commuters for every 100 on one side. The future lines of the 1995 provinces, which did not yet exist, already carried only 54, and those of 2009, 81. The Sardinian lines of 2005 were different. Links that the 2021 map reunited carried 99, and links still separated on the 2021 map carried 191, so in Sardinia the new provinces did not follow weaker links. On the mainland, the new provinces were drawn where commuting across the future line was already thin.

Averaged across the 16 new lines with random effects, post-reform commuting was 93.3 for every 100 expected from the change among pairs on the same side (95\% CI 87.1--99.8). Combining dyadic standard errors gives 93.8 (87.8--100.3). A single pooled fit, in which pairs with more commuters weigh more, gives 101.8 (97.5--106.3): the pooled estimate is close to 100 and its interval includes 100. Monza e Brianza accounts for 54\% of the cross-line commuters of 1991, and the pooled estimate falls below 100 when its treated links are excluded. Twelve of the 16 lines lie below 100, and the estimated between-line standard deviation is 0.12 log points, about 12\% either side of the average. Four lines have point estimates above 100: Monza e Brianza, Rimini, Prato and Carbonia-Iglesias, and the intervals of the last two include 100.

Two checks concern lines whose commuting was already moving before the reform. The pre-trend test flags Monza e Brianza, Fermo, Ogliastra and Carbonia-Iglesias, whose individual intervals for 1991 relative to 2001 exclude 100 (Table S5). Without Monza, the pooled fit gives 92 (87--98) and the random-effects average 92 (86--98); the pooled fit without the treated links that involve any flagged province gives 91 (85--97). The second check keeps short links only. Within 20 km in a straight line, the 1995 splits give 105 in 2011 relative to 1991 (100--111), whereas Sardinian links reunited by the 2021 map give 85 in 2011 relative to 2001 (78--91). By 2011 the provinces had been operative for 16, 6 and 2 years, so the estimates for the later waves are early ones.

\begin{table}[p]
\centering
\begin{threeparttable}
\caption{New Italian provinces: commuting across the lines before and after they were drawn}
\label{tab:table4}
\small

\setlength{\tabcolsep}{5pt}
\renewcommand{\arraystretch}{1.1}
\begin{tabular}{@{}lccc@{}}
\toprule
 & $\beta$ & per 100 & Observations \\
\midrule
\multicolumn{4}{@{}l}{\textit{(a) Before: 1991 cross-section, work commuting}} \\
\addlinespace[0.15em]
\hangindent=1em\hspace*{1em}Lines that already existed & $-$1.116$^{***}$ & 33 & 2,083,272 \\
 & (0.029) &  &  \\
\addlinespace[0.35em]
\hangindent=1em\hspace*{1em}Future lines of the 1995 provinces & $-$0.621$^{***}$ & 54 & 2,083,272 \\
 & (0.094) &  &  \\
\addlinespace[0.35em]
\hangindent=1em\hspace*{1em}Future lines of the 2009 provinces & $-$0.211$^{***}$ & 81 & 2,083,272 \\
 & (0.049) &  &  \\
\addlinespace[0.35em]
\hangindent=1em\hspace*{1em}Future Sardinian lines of 2005, reunited on the 2021 map & $-$0.009\phantom{$^{***}$} & 99 & 2,083,272 \\
 & (0.076) &  &  \\
\addlinespace[0.35em]
\hangindent=1em\hspace*{1em}Future Sardinian lines of 2005, still separate on the 2021 map & \phantom{$-$}0.647$^{***}$ & 191 & 2,083,272 \\
 & (0.119) &  &  \\
\addlinespace[0.6em]
\multicolumn{4}{@{}l}{\textit{(b) After: post-reform change across the 16 new lines, 1991--2011 censuses}} \\
\addlinespace[0.15em]
\hangindent=1em\hspace*{1em}Joint fit: random-effects average of the 16 lines & $-$0.070$^{**}$\phantom{$^{*}$} & 93 & 1,045,084 \\
 & (0.035) &  &  \\
\addlinespace[0.35em]
\hangindent=1em\hspace*{1em}Same, combining dyadic standard errors & $-$0.064$^{*}$\phantom{$^{**}$} & 94 & 1,045,084 \\
 & (0.034) &  &  \\
\addlinespace[0.35em]
\hangindent=1em\hspace*{1em}Sensitivity: average of 15 lines, without Monza e Brianza & $-$0.082$^{**}$\phantom{$^{*}$} & 92 & 1,045,084 \\
 & (0.033) &  &  \\
\addlinespace[0.35em]
\hangindent=1em\hspace*{1em}Pooled fit across all treated links & \phantom{$-$}0.018\phantom{$^{***}$} & 102 & 1,045,084 \\
 & (0.022) &  &  \\
\addlinespace[0.35em]
\hangindent=1em\hspace*{1em}Sensitivity: pooled, without treated Monza e Brianza links & $-$0.085$^{***}$ & 92 & 1,019,812 \\
 & (0.031) &  &  \\
\addlinespace[0.35em]
\hangindent=1em\hspace*{1em}Sensitivity: pooled, without treated links of flagged provinces & $-$0.093$^{***}$ & 91 & 1,014,001 \\
 & (0.034) &  &  \\
\addlinespace[0.6em]
\multicolumn{4}{@{}l}{\textit{(c) Sardinian links separated in 2005 and reunited by the 2021 map}} \\
\addlinespace[0.15em]
\hangindent=1em\hspace*{1em}Before creation: 1991 relative to 2001 & $-$0.049\phantom{$^{***}$} & 95 & 968,626 \\
 & (0.051) &  &  \\
\addlinespace[0.35em]
\hangindent=1em\hspace*{1em}After creation: 2011 relative to 2001 & $-$0.155$^{***}$ & 86 & 968,626 \\
 & (0.041) &  &  \\
\addlinespace[0.6em]
\multicolumn{4}{@{}l}{\textit{(d) Benchmarks: random lines as low as the real ones}} \\
\addlinespace[0.15em]
\hangindent=1em\hspace*{1em}Sardinia 2005, parent provinces: 1 of 200 lines (\textit{p} = 0.010) &  & 88 &  \\
\addlinespace[0.35em]
\hangindent=1em\hspace*{1em}Eight 1995 splits, 2011 vs 1991: 0 of 20,000 means (\textit{p} < 0.0001) &  & 85 &  \\
\bottomrule
\end{tabular}
\begin{tablenotes}[flushleft]
\footnotesize
\item \textit{Note:} PPML estimates of census work commuting. (a) Commuting across the line for every 100 comparable commuters on one side. (b) Post-reform commuting for every 100 expected from the change among same-side pairs. (c) 1991 and 2011 relative to 2001. Standard errors clustered two-way by origin and destination commune, unless labelled dyadic, and by province pair in (c). (d) \textit{p} = (k + 1)/(n + 1) (Section 3.4). $^{*}$\textit{p} < 0.10, $^{**}$\textit{p} < 0.05, $^{***}$\textit{p} < 0.01.
\end{tablenotes}
\end{threeparttable}
\end{table}

Sardinia, where four provinces were created at once in 2005, can be set against random lines through unchanged provinces elsewhere in Italy that separate similar numbers of pairs. Across the links separated in 2005 and reunited by the 2021 map, commuting in 2011 was 86 for every 100 relative to 2001 (79--93). In 1991 it had been 95 (86--105), an interval that includes 100. Estimated on the parent provinces alone, these lines give 88, and 1 of 200 random lines is as low ($p=0.010$). Taking all the Sardinian lines of 2005 together gives 91 (86--96) in 2011, after 92 (84--101) in 1991. The eight 1995 splits, each estimated inside its parent province, average 85 in 2011 relative to 1991, and 0 of 20,000 resampled means of eight two-centre cuts are as low ($p<0.0001$).

\subsection{Inside functional areas}

\begin{figure}[!htbp]
\centering
\includegraphics[width=\textwidth]{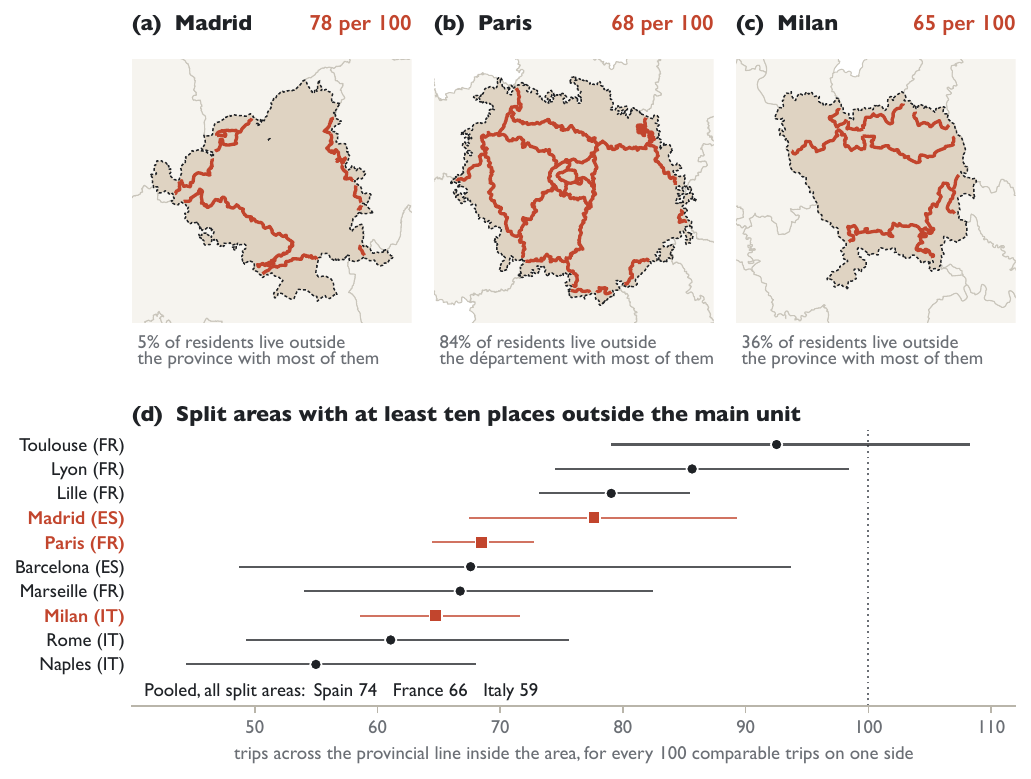}
\caption{Provincial lines inside functional urban areas.\newline
\textit{Note:} (a)--(c) Functional urban areas (dotted) and the provincial lines inside them (red); maps not to scale. (d) Areas with at least ten sampled places outside the main unit, with 95\% dyadic intervals; squares: mapped areas. France at equal straight-line distance (Table S6).\newline
\textit{Sources:} Eurostat functional urban areas (LAU 2024); municipal boundaries from IGN, geo.api.gouv.fr and ISTAT; author's calculations.}
\label{fig:fua}
\end{figure}

A gap at a provincial line could be the edge between two labour markets. Eurostat's functional urban areas, each formed around one or more cities and their commuting zone, are delineated from 2021 census commuting \citep{eurostat2025fua}. Provincial lines split 6 of Spain's 68 functional urban areas, 43 of France's 74 and 21 of Italy's 83. In 2, 15 and 10 of them, respectively, at least 5\% of residents live outside the province or \fw{d{\'e}partement} with most residents (9 in Italy on the 2011 provinces). I then pool all pairs inside the split areas and compare their flows at equal travel time, or straight-line distance in France: trips in Spain in 2024, and commuters in France in 2022 and in Italy in 2011. Lines in use carry 74 flows for every 100 in Spain, 66 in France and 59 in Italy (Figure~\ref{fig:fua}, Table S6). Madrid, Paris and Milan, the areas with most residents on the other side of a line, give 78, 68 and 65. The gap remains visible inside zones drawn from census commuting rather than from the flows measured here.

\section{Discussion}\label{sec:discussion}

\subsection{What current and historical lines tell us}

In Spain and France, a provincial line in use marks a large gap in daily travel whatever its 1789 status, while 1789 boundaries that separate no province or \fw{d{\'e}partement} today mark small ones. These present-day flows show that a gap goes mainly with a line being in use rather than with its 1789 status, but not how wide the gap was when the line was drawn. Boundaries that stayed in use may also differ from those that were dropped in ways the historical maps do not record.

The pattern fits the view of boundaries as institutions, reproduced through the practices organised on each side of them \citep{paasi1999}. A provincial line in use is also the edge of a council, a hospital network, school catchments and bus contracts, and the places on either side are organised apart; a line that no longer carries such arrangements marks little gap. It also bears on the choice between administrative and functional units, which changes estimates of regional wages and productivity \citep{meekes2023, hincks2025}. The two maps are not independent: flows inside functional areas still differ across the administrative lines that cut them, as daily movement does across the internal borders of the Schengen area \citep{jarv2026}.

Italy supplies the order of events. On the mainland, the future lines of 1995 and 2009 already separated weaker links in 1991. After the reforms, the random-effects average across the 16 new lines shows a fall of about 7\%, with wide differences between lines. Its version with dyadic standard errors includes 100, and the two pre-reform censuses flag four of the later lines. The pooled fit, which Monza e Brianza dominates, shows no clear change. The 1991 gaps and the later change come from different comparisons: the change does not say what share of the Italian gaps the reforms added, nor how much of the wider gaps in Spain and France the lines created. The Sardinian lines of 2005, which did not follow weaker links, also show a fall. Where timing is observable, then, provincial lines mostly follow existing divisions and deepen them, if at all, modestly. Where only today's flows exist, lines in use mark large gaps whose origin cannot be dated. Most new Italian provinces were created where separation was already visible, so the Italian change speaks to reforms of that kind more than to lines imposed from the centre, as in 1790 and 1833. Denmark offers a descriptive comparison in the other direction: after its counties were abolished in 2007, commuting across the former county lines stayed almost as low relative to commuting within them as before (Table S7 in the supplemental data online).

The gap also varies widely across borders (Table S8) and persists inside functional urban areas, where two provinces can share one commuting zone while their residents use separate hospitals, schools and bus networks. Across Spanish provincial lines, pairs that share a health area, the catchment of a public hospital, exchange about twice as many trips as other cross-province pairs (Table S4). The estimate describes an association, and existing travel could help determine the catchments.

\subsection{Limitations and future research}

Travel time is car time on today's roads, and transport networks partly followed administrative decisions, as the Spanish railways did \citep{estebanoliver2026}. Current road times can absorb part of a boundary-related difference that runs through the transport network; the estimates compare flows given today's access. The Spanish trips come from one operator's records, expanded to the population. The register-based census of 2021, with a different year, source and purpose of travel, also shows lower flows across current provincial lines, and for lines through one mapped district its estimate is lower than the mobile-phone estimate. Two kinds of data would take the comparison further. Flows by mode, with scheduled public-transport times beyond the intercity buses of Table S4, would show whether the gap at a line is mainly a break in services or also appears in car travel. Measured commuting after 2011 for the same Italian pairs would extend the before-and-after comparison for the reforms of 2005 and 2009, whose post-reform estimates rest on a single census.

\section{Conclusion and policy implications}\label{sec:conclusion}

Across Spain and France, current provincial lines mark large gaps in daily travel whatever their 1789 status. The older Spanish boundaries and French pre-1790 lines absent from both \fw{d{\'e}partement} maps mark smaller gaps, and estimates for retired 1790 \fw{d{\'e}partement} lines vary with the sample. In Italy, the future lines of 1995 and 2009 already separated weaker links, and the 16 new lines saw a fall of about 7\% on average, while the pooled fit shows no clear change.

Administrative lines are a poor guide to where a functional region ends, and a functional region does not erase the lines inside it. Within the Madrid, Paris and Milan commuting areas, cross-border flows are 22\%, 32\% and 35\% lower than comparable flows on one side; in Paris the comparison uses straight-line distance.

The results suggest who should look, and where. When neighbouring transport authorities revise timetables or fares in a divided commuting area, they can examine the same cross-boundary links together: compare scheduled travel times, service catchments and observed flows on each link with similar links on either side, and use that comparison to decide which connections to investigate first. In the Henares corridor this means the regional governments of Madrid and Castilla-La Mancha and the national ministry, which licenses bus routes between regions. The same comparison suits health areas and school catchments drawn up to a provincial line. Statistical offices can help by publishing indicators for functional urban areas alongside provinces and \fw{d{\'e}partements}. When the map itself changes, the Italian censuses show why an evaluation of a new boundary needs to start before the reform: most new lines followed links that were already weaker. Flows recorded before the change, and followed on the same links afterwards, separate what the reform did from what it found.

Azuqueca de Henares and Meco, 14 minutes apart, exchange well under half the trips that Azuqueca exchanges with Alovera. The two towns share one valley and one motorway, but not a province, and the line between them runs through what was a single district in 1789. Whether the line created that division or followed it, it now marks it. For the people who live there, the practical question is which buses, health services and schools they can reach across the line, and whether each side plans them with the other in view.

\section*{Declarations}
\subsection*{Funding}
This research received no specific grant from any funding agency in the public, commercial or not-for-profit sectors.

\subsection*{Disclosure statement}
The author reports there are no competing interests to declare.

\subsection*{Data availability statement}
The code that builds every table and figure, together with the road travel-time matrices computed for this paper and a manifest of all sources, is openly available at Zenodo: \url{https://doi.org/10.5281/zenodo.24587173}. The source data are public and are not redistributed; Section S9 of the supplemental data gives each release and access route.
\begin{itemize}
\item Spanish trips: Ministry of Transport, open mobility study, municipal trip matrices for 2024 (\url{https://movilidad-opendata.mitma.es/estudios_basicos/}).
\item Spanish census commuting: National Statistics Institute (INE), anonymised 2021 census work and study matrices (\url{https://www.ine.es/metodologia/t20/matriz_ocu_anonim.xlsb}, \url{https://www.ine.es/metodologia/t20/matriz_est_anonim.xlsx}).
\item French commuting: INSEE, 2022 census mobility files (\url{https://www.insee.fr/fr/statistiques/8582949}).
\item Italian commuting: ISTAT commuting matrices of the 1991, 2001 and 2011 censuses (\url{https://www.istat.it/non-categorizzato/matrici-del-pendolarismo/}); Italian travel times: ISTAT--TomTom road matrices (\url{https://www.istat.it/notizia/matrici-di-contiguita-distanza-e-pendolarismo/}).
\item Historical maps: the 1789 Spanish districts from the Floridablanca gazetteer of the Universidad Autónoma de Madrid (CC BY-SA); the 1789 French \fw{bailliages} and \fw{généralités} from Gay, Gobbi and Goñi (Harvard Dataverse, \url{https://doi.org/10.7910/DVN/T8UXHK}, CC BY 4.0); the 1790 \fw{départements} from Chambru (Harvard Dataverse, \url{https://doi.org/10.7910/DVN/HJISNR}, CC BY-NC-SA 4.0). These layers are used under their original licences.
\item Road networks for Spain and France: OpenStreetMap extracts of November 2026 (\textcopyright{} OpenStreetMap contributors, ODbL).
\item Denmark and Norway (supplemental data): Statistics Denmark tables PENDAB1, PENDAB11 and PEND100; Statistics Norway table 03321.
\item Functional urban areas come from the Eurostat table of local administrative units 2024. The maps of Figure 5 use municipal boundaries from the Spanish National Geographic Institute (IGN, CC BY 4.0), the French government's geo.api.gouv.fr (Licence Ouverte 2.0) and ISTAT (CC BY 4.0). Municipal centroids for Denmark and Norway come from Eurostat GISCO (\textcopyright{} EuroGeographics for the administrative boundaries).
\end{itemize}

\subsection*{Ethics statement}
The study uses only published, anonymised statistical files and open map data. It involves no contact with people and no data on identifiable individuals.

\subsection*{Author contributions (CRediT)}
Alejandro Treny Ortega: conceptualisation, data curation, formal analysis, investigation, methodology, software, visualisation, writing -- original draft, writing -- review and editing.

\subsection*{Declaration on the use of generative AI}
Generative AI tools were used as assistants in writing and checking the analysis code and in preparing the figures. The author reviewed and verified all code and figures and takes full responsibility for the content of the article.

\bibliographystyle{apacite7}
{\raggedright\sloppy\interlinepenalty=10000
\bibliography{references}

@article{anderson2003,
  author = {Anderson, James E and van Wincoop, Eric},
  title = {{Gravity with gravitas: A solution to the border puzzle}},
  year = {2003},
  journal = {American Economic Review},
  volume = {93},
  number = {1},
  pages = {170--192},
  doi = {10.1257/000282803321455214},
}

@article{aronow2015,
  author = {Aronow, Peter M. and Samii, Cyrus and Assenova, Valentina A.},
  title = {{Cluster-robust variance estimation for dyadic data}},
  year = {2015},
  journal = {Political Analysis},
  volume = {23},
  number = {4},
  pages = {564--577},
  doi = {10.1093/pan/mpv018},
}

@article{becker2016,
  author = {Becker, Sascha O. and Boeckh, Katrin and Hainz, Christa and Woessmann, Ludger},
  title = {{The empire is dead, long live the empire! Long-run persistence of trust and corruption in the bureaucracy}},
  year = {2016},
  journal = {The Economic Journal},
  volume = {126},
  number = {590},
  pages = {40--74},
  doi = {10.1111/ecoj.12220},
}

@book{burgueno1996,
  author = {Burgueño, Jesús},
  title = {{Geografía política de la España constitucional: la división provincial}},
  year = {1996},
  publisher = {Centro de Estudios Constitucionales},
  isbn = {8425910102},
}

@article{dell2010,
  author = {Dell, Melissa},
  title = {{The persistent effects of Peru's mining mita}},
  year = {2010},
  journal = {Econometrica},
  volume = {78},
  number = {6},
  pages = {1863--1903},
  doi = {10.3982/ecta8121},
}

@article{fafchamps2007,
  author = {Fafchamps, Marcel and Gubert, Flore},
  title = {{The formation of risk sharing networks}},
  year = {2007},
  journal = {Journal of Development Economics},
  volume = {83},
  number = {2},
  pages = {326--350},
  doi = {10.1016/j.jdeveco.2006.05.005},
}

@article{garridolopez2000,
  author = {Garrido López, Carlos},
  title = {{El diputado provincial como representante}},
  year = {2000},
  journal = {Revista Española de Derecho Constitucional},
  pages = {115--138},
  url = {https://www.cepc.gob.es/sites/default/files/2021-12/25533redc060113.pdf},
  number = {60},
  volume = {20},
}

@article{gilpareja2005,
  author = {Gil-Pareja, Salvador and Llorca-Vivero, Rafael and Mart{\'i}nez-Serrano, Jos{\'e} A. and Oliver-Alonso, Josep},
  title = {{The border effect in Spain}},
  year = {2005},
  journal = {The World Economy},
  volume = {28},
  number = {11},
  pages = {1617--1631},
  doi = {10.1111/j.1467-9701.2005.00749.x},
}

@article{grosfeld2015,
  author = {Grosfeld, Irena and Zhuravskaya, Ekaterina},
  title = {{Cultural vs. economic legacies of empires: Evidence from the partition of Poland}},
  year = {2015},
  journal = {Journal of Comparative Economics},
  volume = {43},
  number = {1},
  pages = {55--75},
  doi = {10.1016/j.jce.2014.11.004},
}

@incollection{head2014,
  author = {Head, Keith and Mayer, Thierry},
  title = {{Gravity equations: Workhorse, toolkit, and cookbook}},
  year = {2014},
  booktitle = {Handbook of International Economics},
  publisher = {Elsevier},
  volume = {4},
  pages = {131--195},
  doi = {10.1016/b978-0-444-54314-1.00003-3},
  editor = {Gopinath, Gita and Helpman, Elhanan and Rogoff, Kenneth},
}

@article{helble2007,
  author = {Helble, Matthias},
  title = {{Border effect estimates for France and Germany combining international trade and intranational transport flows}},
  year = {2007},
  journal = {Review of World Economics},
  volume = {143},
  number = {3},
  pages = {433--463},
  doi = {10.1007/s10290-007-0116-x},
}

@article{mccallum1995,
  author = {McCallum, John},
  title = {{National borders matter: Canada-U.S. regional trade patterns}},
  year = {1995},
  journal = {American Economic Review},
  pages = {615--623},
  url = {https://www.jstor.org/stable/2118191},
  number = {3},
  volume = {85},
}

@article{michalopoulos2016,
  author = {Michalopoulos, Stelios and Papaioannou, Elias},
  title = {{The long-run effects of the Scramble for Africa}},
  year = {2016},
  journal = {American Economic Review},
  volume = {106},
  number = {7},
  pages = {1802--1848},
  doi = {10.1257/aer.20131311},
}

@article{nitsch2013,
  author = {Nitsch, Volker and Wolf, Nikolaus},
  title = {{Tear down this wall: On the persistence of borders in trade}},
  year = {2013},
  journal = {Canadian Journal of Economics/Revue canadienne d'économique},
  volume = {46},
  number = {1},
  pages = {154--179},
  doi = {10.1111/caje.12002},
}

@article{otoperalias2016,
  author = {Oto-Peralías, Daniel and Romero-Ávila, Diego},
  title = {{The economic consequences of the Spanish Reconquest: The long-term effects of medieval conquest and colonization}},
  year = {2016},
  journal = {Journal of Economic Growth},
  volume = {21},
  number = {4},
  pages = {409--464},
  doi = {10.1007/s10887-016-9132-9},
}

@article{otoperalias2017,
  author = {Oto-Peralías, Daniel and Romero-Ávila, Diego},
  title = {{Historical frontiers and the rise of inequality: The case of the frontier of Granada}},
  year = {2017},
  journal = {Journal of the European Economic Association},
  volume = {15},
  number = {1},
  pages = {54--98},
  doi = {10.1093/jeea/jvw004},
}

@article{ratti2010,
  author = {Ratti, Carlo and Sobolevsky, Stanislav and Calabrese, Francesco and Andris, Clio and Reades, Jonathan and Martino, Mauro and Claxton, Rob and Strogatz, Steven H.},
  title = {{Redrawing the map of Great Britain from a network of human interactions}},
  year = {2010},
  journal = {PLoS ONE},
  volume = {5},
  number = {12},
  pages = {e14248},
  doi = {10.1371/journal.pone.0014248},
}

@article{silva2006,
  author = {{Santos Silva}, J. M. C. and Tenreyro, Silvana},
  title = {{The log of gravity}},
  year = {2006},
  journal = {The Review of Economics and Statistics},
  volume = {88},
  number = {4},
  pages = {641--658},
  doi = {10.1162/rest.88.4.641},
}

@article{sobolevsky2013,
  author = {Sobolevsky, Stanislav and Szell, Michael and Campari, Riccardo and Couronné, Thomas and Smoreda, Zbigniew and Ratti, Carlo},
  title = {{Delineating geographical regions with networks of human interactions in an extensive set of countries}},
  year = {2013},
  journal = {PLoS ONE},
  volume = {8},
  number = {12},
  pages = {e81707},
  doi = {10.1371/journal.pone.0081707},
}

@article{tajaduratejada2019,
  author = {Tajadura Tejada, Javier},
  title = {{El futuro de las provincias y las diputaciones provinciales ante una reforma de la Constitución territorial}},
  year = {2019},
  journal = {Teoría y Realidad Constitucional},
  volume = {43},
  pages = {229--256},
  doi = {10.5944/trc.43.2019.24409},
}

@article{thiemann2010,
  author = {Thiemann, Christian and Theis, Fabian and Grady, Daniel and Brune, Rafael and Brockmann, Dirk},
  title = {{The structure of borders in a small world}},
  year = {2010},
  journal = {PLoS ONE},
  volume = {5},
  number = {11},
  pages = {e15422},
  doi = {10.1371/journal.pone.0015422},
}

@article{wolf2000,
  author = {Wolf, Holger C.},
  title = {{Intranational home bias in trade}},
  year = {2000},
  journal = {The Review of Economics and Statistics},
  volume = {82},
  number = {4},
  pages = {555--563},
  doi = {10.1162/003465300559046},
}

@article{wolf2005,
  author = {Wolf, Nikolaus},
  title = {{Path dependent border effects: The case of Poland's reunification (1918--1939)}},
  year = {2005},
  journal = {Explorations in Economic History},
  volume = {42},
  number = {3},
  pages = {414--438},
  doi = {10.1016/j.eeh.2004.10.002},
}

@article{halas2024,
  author = {Halás, Marián},
  title = {{Temporality in the delimitation of functional regions: The use of mobile phone location data}},
  year = {2024},
  journal = {Regional Studies},
  volume = {58},
  number = {11},
  pages = {2175--2187},
  doi = {10.1080/00343404.2024.2325612},
}

@article{casadodiaz2000,
  author = {Casado-Díaz, J. M.},
  title = {{Local labour market areas in Spain: A case study}},
  year = {2000},
  journal = {Regional Studies},
  volume = {34},
  number = {9},
  pages = {843--856},
  doi = {10.1080/00343400020002976},
}

@article{martinezbernabeu2022,
  author = {Martínez-Bernabéu, Lucas and Casado-Díaz, José Manuel},
  title = {{Automatic delimitation of labour market areas based on multi-criteria optimisation: The case of Spain 2011}},
  year = {2022},
  journal = {Environment and Planning B: Urban Analytics and City Science},
  volume = {49},
  number = {2},
  pages = {654--670},
  doi = {10.1177/23998083211021104},
}

@article{estebanoliver2026,
  author = {Esteban-Oliver, Guillermo and Sanchís-Maldonado, Víctor and {Barquín Gil}, Rafael},
  title = {{A well-tracked path? Assessing the factors behind the expansion of Spain's nineteenth-century railway network}},
  year = {2026},
  journal = {The Journal of Transport History},
  volume = {47},
  number = {1},
  pages = {7--40},
  doi = {10.1177/00225266251374547},
}

@misc{ine2021methods,
  author = {{Instituto Nacional de Estadística}},
  title = {{Censos de Población y Viviendas 2021: Metodología}},
  url = {https://www.ine.es/censos2021/censos2021_meto.pdf},
  year = {n.d.},
}

@misc{tgssccc,
  author = {{Tesorería General de la Seguridad Social}},
  title = {{Códigos de Cuenta de Cotización}},
  url = {https://www.seg-social.es/wps/portal/wss/internet/EstadisticasPresupuestosEstudios/Estadisticas/EST20},
  year = {n.d.},
}

@article{persyn2016,
  author = {Persyn, Damiaan and Torfs, Wouter},
  title = {{A gravity equation for commuting with an application to estimating regional border effects in Belgium}},
  year = {2016},
  journal = {Journal of Economic Geography},
  volume = {16},
  number = {1},
  pages = {155--175},
  doi = {10.1093/jeg/lbv003},
}

@article{yu2025,
  author = {Yu, Ling and Zhao, Pengjun and Zhang, Mengzhu and Feng, Yongheng},
  title = {{Unveiling the hidden effects of multilevel administrative boundaries on human mobility}},
  year = {2025},
  journal = {Journal of Transport Geography},
  volume = {128},
  pages = {104337},
  doi = {10.1016/j.jtrangeo.2025.104337},
}

@article{wilson2026,
  author = {Wilson, Riley},
  title = {{The isolated states of America: Home state bias and the impact of state borders on mobility}},
  year = {2026},
  journal = {Journal of Labor Economics},
  volume = {44},
  number = {2},
  pages = {667--707},
  doi = {10.1086/732768},
}

@misc{cortes1822,
  author = {{Cortes de España}},
  title = {{Decreto de 27 de enero de 1822 sobre la división provisional del territorio español}},
  year = {1822},
  url = {https://www.congreso.es/es/cem/vidparl1820-3},
}

@misc{gazeta1833,
  author = {{Gobierno de España}},
  title = {{Real decreto de 30 de noviembre de 1833 sobre la división territorial de la Península e islas adyacentes}},
  year = {1833},
  url = {https://www.boe.es/gazeta/dias/1833/12/03/pdfs/GMD-1833-154.pdf},
}

@article{meekes2023,
  author = {Meekes, Jordy and Hassink, Wolter H. J.},
  title = {{Endogenous local labour markets, regional aggregation and agglomeration economies}},
  journal = {Regional Studies}, year = {2023}, volume = {57}, number = {1}, pages = {13--25},
  doi = {10.1080/00343404.2022.2050893}}

@article{fritsch2024,
  author = {Fritsch, Michael and Obschonka, Martin and Wahl, Fabian and Wyrwich, Michael},
  title = {{On the Roman origins of entrepreneurship and innovation in Germany}},
  journal = {Regional Studies}, year = {2024}, volume = {58}, number = {7}, pages = {1446--1463},
  doi = {10.1080/00343404.2023.2276341}}

@article{jarv2026,
  author = {J{\"a}rv, Olle and Aagesen, H{\aa}vard W. and Poorthuis, Ate},
  title = {{Reimagining functional cross-border regions in Europe through the mobilities of people}},
  journal = {Regional Studies}, year = {2026}, volume = {60}, number = {1}, pages = {2601248},
  doi = {10.1080/00343404.2025.2601248}}

@article{hincks2025,
  author = {Hincks, Stephen and Arbabi, Hadi and Hamilton, Ruth},
  title = {{Building geodemographic regions: Commuting, productivity and uneven spatial development in England and Wales}},
  journal = {Regional Studies}, year = {2025}, volume = {59}, number = {1}, pages = {2485132},
  doi = {10.1080/00343404.2025.2485132}}

@article{paasi1999,
  author = {Paasi, Anssi},
  title = {{Boundaries as social practice and discourse: The Finnish--Russian border}},
  journal = {Regional Studies}, year = {1999}, volume = {33}, number = {7}, pages = {669--680},
  doi = {10.1080/00343409950078701}}

@article{ahlfeldt2015,
  author = {Ahlfeldt, Gabriel M. and Redding, Stephen J. and Sturm, Daniel M. and Wolf, Nikolaus},
  title = {{The economics of density: Evidence from the Berlin Wall}},
  journal = {Econometrica}, year = {2015}, volume = {83}, number = {6}, pages = {2127--2189},
  doi = {10.3982/ECTA10876}}

@misc{ortegogil,
  author = {Ortego Gil, Pedro},
  title = {{Historia de la Diputaci{\'o}n Provincial de Guadalajara (1813--1845)}},
  year = {n.d.},
  url = {https://bipgu.es/wp-content/uploads/HistoriaDeLaDiputacion.pdf}}

@misc{chambru2020,
  author = {Chambru, C{\'e}dric},
  title = {{French d{\'e}partements in 1790 (GIS layer)} {(Version 4)}},
  type = {Data set},
  year = {2020}, howpublished = {Harvard Dataverse},
  doi = {10.7910/DVN/HJISNR}}

@misc{gay2024atlas,
  author = {Gay, Victor and Gobbi, Paula E. and Go{\~n}i, Marc},
  title = {{Atlas of local jurisdictions of Ancien R{\'e}gime France: Bailliages in 1789} {(Version 2.0)}},
  type = {Data set},
  year = {2024}, howpublished = {Harvard Dataverse},
  doi = {10.7910/DVN/T8UXHK}}

@misc{mitma2024,
  author = {{Ministerio de Transportes y Movilidad Sostenible}},
  title = {{Estudio de movilidad con Big Data: Matrices de viajes por municipios, 2024}},
  type = {Data set},
  year = {2024},
  url = {https://movilidad-opendata.mitma.es/estudios_basicos/}}

@misc{insee2022mobpro,
  author = {{INSEE}},
  title = {{Mobilit{\'e}s professionnelles en 2022: D{\'e}placements domicile--lieu de travail. Recensement de la population, base flux de mobilit{\'e}}},
  type = {Data set},
  year = {2025},
  url = {https://www.insee.fr/fr/statistiques/8582949}}

@misc{istat2011pendolarismo,
  author = {{ISTAT}},
  title = {{Matrici del pendolarismo: Censimenti della popolazione 1991, 2001 e 2011}},
  type = {Data set},
  year = {n.d.},
  url = {https://www.istat.it/non-categorizzato/matrici-del-pendolarismo/}}

@misc{istat2023distanze,
  author = {{ISTAT}},
  title = {{Matrici di contiguit{\`a}, distanza e pendolarismo}},
  type = {Data set},
  year = {2023},
  url = {https://www.istat.it/notizia/matrici-di-contiguita-distanza-e-pendolarismo/}}

@misc{scuam1789,
  author = {{SCUAM}},
  title = {{Nomencl{\'a}tor de Floridablanca (1789)}},
  type = {Data set},
  year = {n.d.}, howpublished = {Servicio de Cartograf{\'i}a, Universidad Aut{\'o}noma de Madrid},
  url = {https://guiadigital.uam.es/SCUAM/documentacion/nomenclator_floridablanca.php}}

@misc{eurostat2025fua,
  author = {{Eurostat}},
  title = {{Urban Audit 2024: Functional urban areas and local administrative units}},
  type = {Data set},
  year = {2025}, howpublished = {GISCO},
  url = {https://ec.europa.eu/eurostat/web/gisco/geodata/statistical-units}}

@misc{pyfixest,
  author = {{The PyFixest Authors}},
  title = {{pyfixest: Fast high-dimensional fixed effect estimation in Python} {(Version 0.70.0)}},
  type = {Computer software},
  year = {2025},
  url = {https://github.com/py-econometrics/pyfixest}}
}

\clearpage
\setcounter{table}{0}
\renewcommand{\thetable}{S\arabic{table}}
\fancyhead[L]{\small Supplemental data: Do provincial lines make regions or follow them?}
\section*{Supplemental data}

All tables report trips across a line for every 100 comparable trips on one side, $100\exp(\beta)$, with 95\% intervals, as in the main article, unless a table says otherwise. Every number is generated from the results files of the replication package. Section S9 lists the data sources and software.

\needspace{18\baselineskip}
\subsection*{S1. Inference in the Spanish estimates}

The main article uses dyadic standard errors, which allow any two pairs of places that share a place to be correlated. Table~\ref{tab:tableS1} repeats the five Spanish classes with clustering by origin and destination zone and by origin and destination province. Lines in use separate flows under all three; the small gaps at lines no longer in use are less precisely estimated.

\begin{table}[!htbp]
\centering
\begin{threeparttable}
\caption{Spain: the five kinds of line under three ways of computing 95\% confidence intervals}
\label{tab:tableS1}
\small

\renewcommand{\arraystretch}{1.2}
\begin{tabular}{lcccc}
\toprule
 & per 100 & Dyadic & Zone & Province \\
\midrule
Already a provincial line in 1789 & 57 & [49, 66] & [51, 63] & [47, 69] \\
On a 1789 district line & 59 & [47, 74] & [50, 69] & [51, 68] \\
Through one 1789 district & 65 & [53, 79] & [56, 74] & [63, 67] \\
1789 provincial line, now within one province & 96 & [85, 109] & [88, 105] & [91, 102] \\
1789 district line, not a provincial line today & 93 & [84, 102] & [87, 99] & [82, 104] \\
\bottomrule
\end{tabular}
\begin{tablenotes}[flushleft]
\footnotesize
\item \textit{Note:} Weekday trips, MITMA 2024 (mean of 97 Tuesday-to-Thursday working days). PPML with origin and destination effects, 2-minute road-time bands by number of merged municipalities in the zone pair, and controls for same autonomous community, summed area, smaller population, climb, ruggedness, elevation difference, river crossings and change of official language; 108,924 zone pairs. Lines are classified by comparing the 1789 map with today's: a line through one 1789 district separates two places of one mapped 1789 district that are now in different provinces. Dyadic: any two pairs sharing a zone may be correlated (main text). Zone: two-way clustering by origin and destination zone. Province: two-way clustering by origin and destination province. Lines no longer in use have small gaps that are less precisely estimated than those of lines in use.
\end{tablenotes}
\end{threeparttable}
\end{table}

\FloatBarrier

\clearpage
\subsection*{S2. France: eleven line classes and the reference group}

The French model estimates eleven line classes against one reference group, the pairs that share every current and historical unit: 1790 lines still in use, lines drawn after 1790, 1790 lines that were later dropped, and older lines that were \fw{d{\'e}partement} lines neither in 1790 nor today, each by the 1789 boundary it follows. Table~\ref{tab:tableS2} gives all eleven, with and without \^{I}le-de-France, and the number of pairs behind each.

\begin{table}[!htbp]
\centering
\begin{threeparttable}
\caption{France: the eleven line classes, with and without Île-de-France}
\label{tab:tableS2}
\small

\renewcommand{\arraystretch}{1.2}
\begin{tabular}{@{}>{\raggedright\arraybackslash}p{6.4cm}cccc@{}}
\toprule
 & \multicolumn{2}{c}{All France} & \multicolumn{2}{c}{Without Île-de-France} \\
\cmidrule(lr){2-3}\cmidrule(lr){4-5}
 & Pairs & per 100 [CI] & Pairs & per 100 [CI] \\
\midrule
\multicolumn{5}{@{}l}{\textit{In use: drawn in 1790}} \\
\addlinespace[0.15em]
\hangindent=1em\hspace*{1em}1790 line on a 1789 \textit{généralité} line & 288,792 & 60 [55, 65] & 250,258 & 62 [56, 67] \\
\hangindent=1em\hspace*{1em}1790 line on a 1789 \textit{bailliage} line & 316,365 & 58 [56, 61] & 193,154 & 61 [58, 65] \\
\hangindent=1em\hspace*{1em}1790 line through one 1789 \textit{bailliage} & 114,913 & 66 [63, 70] & 42,863 & 69 [65, 73] \\
\addlinespace[0.6em]
\multicolumn{5}{@{}l}{\textit{In use: drawn after 1790}} \\
\addlinespace[0.15em]
\hangindent=1em\hspace*{1em}Post-1790 line on a \textit{généralité} line & 14,068 & 59 [52, 67] & 10,094 & 61 [52, 71] \\
\hangindent=1em\hspace*{1em}Post-1790 line on a \textit{bailliage} line & 61,426 & 63 [59, 68] & 22,874 & 64 [55, 75] \\
\hangindent=1em\hspace*{1em}Post-1790 line through one 1790 \textit{département} and one \textit{bailliage} & 66,462 & 71 [65, 77] & 16,812 & 67 [60, 73] \\
\addlinespace[0.6em]
\multicolumn{5}{@{}l}{\textit{1790 département line absent from the current map}} \\
\addlinespace[0.15em]
\hangindent=1em\hspace*{1em}On a \textit{généralité} line & 5,778 & 104 [80, 135] & 5,778 & 105 [80, 137] \\
\hangindent=1em\hspace*{1em}On a \textit{bailliage} line & 1,192 & 79 [70, 90] & 898 & 116 [83, 161] \\
\hangindent=1em\hspace*{1em}Through one \textit{bailliage} & 2,602 & 90 [82, 100] & 630 & 98 [81, 117] \\
\addlinespace[0.6em]
\multicolumn{5}{@{}l}{\textit{Older line, a département line in neither map}} \\
\addlinespace[0.15em]
\hangindent=1em\hspace*{1em}1789 \textit{généralité} line, in neither map & 100,108 & 94 [86, 103] & 96,212 & 95 [86, 104] \\
\hangindent=1em\hspace*{1em}1789 \textit{bailliage} line, in neither map & 407,799 & 92 [90, 94] & 357,343 & 92 [90, 95] \\
\bottomrule
\end{tabular}
\begin{tablenotes}[flushleft]
\footnotesize
\item \textit{Note:} The eleven line classes of the French model (road time, 2-minute bands), each against the reference group: pairs that share a current \textit{département}, a 1790 \textit{département}, a 1789 \textit{généralité} and a 1789 \textit{bailliage}. Each cell: trips across the line for every 100 on one side, with the 95\% dyadic interval. Pairs: directed pairs of each class retained in the model. Lines no longer in use: 1790 \textit{département} lines absent from the current map, and older lines that were \textit{département} lines in neither map. The retired 1790 lines have few pairs and imprecise estimates that change when Île-de-France is left out.
\end{tablenotes}
\end{threeparttable}
\end{table}

\FloatBarrier

\clearpage
\subsection*{S3. France: distance measures and samples}

Table~\ref{tab:tableS3} repeats three French classes with road time in two-minute and five-minute bands, with straight-line distance, terrain and rivers added, and with straight-line distance alone, each with and without \^{I}le-de-France.

\begin{table}[!htbp]
\centering
\begin{threeparttable}
\caption{France: three kinds of line under alternative distance measures and samples}
\label{tab:tableS3}
\small

\renewcommand{\arraystretch}{1.2}
\begin{tabular}{@{}l>{\centering\arraybackslash}p{3.6cm}>{\centering\arraybackslash}p{3.6cm}>{\centering\arraybackslash}p{3.6cm}@{}}
\toprule
 & 1790 line through one \textit{bailliage} & Post-1790 line through one \textit{bailliage} & 1789 \textit{généralité} boundary, within one \textit{département} in both maps \\
\midrule
\multicolumn{4}{@{}l}{\textit{Road time, 2-min bands (main)}} \\
\addlinespace[0.15em]
\hangindent=1em\hspace*{1em}All France & 66 [63, 70] & 71 [65, 77] & 94 [86, 103] \\
\hangindent=1em\hspace*{1em}Without Île-de-France & 69 [65, 73] & 67 [60, 73] & 95 [86, 104] \\
\addlinespace[0.6em]
\multicolumn{4}{@{}l}{\textit{Road time, 5-min bands}} \\
\addlinespace[0.15em]
\hangindent=1em\hspace*{1em}All France & 64 [61, 67] & 68 [62, 74] & 91 [83, 101] \\
\hangindent=1em\hspace*{1em}Without Île-de-France & 67 [63, 71] & 64 [58, 69] & 92 [83, 102] \\
\addlinespace[0.6em]
\multicolumn{4}{@{}l}{\textit{Road time + straight-line distance, terrain and rivers}} \\
\addlinespace[0.15em]
\hangindent=1em\hspace*{1em}All France & 71 [67, 75] & 72 [67, 78] & 97 [93, 102] \\
\hangindent=1em\hspace*{1em}Without Île-de-France & 71 [67, 76] & 69 [63, 75] & 98 [92, 104] \\
\addlinespace[0.6em]
\multicolumn{4}{@{}l}{\textit{Straight-line distance, 2-km bands}} \\
\addlinespace[0.15em]
\hangindent=1em\hspace*{1em}All France & 67 [63, 71] & 62 [58, 67] & 96 [91, 101] \\
\hangindent=1em\hspace*{1em}Without Île-de-France & 71 [67, 77] & 67 [61, 74] & 94 [89, 99] \\
\bottomrule
\end{tabular}
\begin{tablenotes}[flushleft]
\footnotesize
\item \textit{Note:} Home-to-work commuting, INSEE 2022, communes of at least 1,000 residents within 50 km. Each cell: trips across the line for every 100 on one side, with the 95\% dyadic interval. Clustering by origin and destination \textit{département} instead gives [61, 73] for the main estimate of the first column. The terrain specification adds log straight-line distance, the elevation difference between the communes, terrain roughness and a river-crossing indicator.
\end{tablenotes}
\end{threeparttable}
\end{table}

\FloatBarrier

\clearpage
\subsection*{S4. Spain: other measures of movement}

Table~\ref{tab:tableS4} replaces the mobile-phone trips with census work and study commuting and with scheduled intercity bus services, and reports how many more trips cross a provincial line between places that share a health area.

\begin{table}[!htbp]
\centering
\begin{threeparttable}
\caption{Spain: other measures of movement}
\label{tab:tableS4}
\small

\renewcommand{\arraystretch}{1.2}
\begin{tabular}{@{}>{\raggedright\arraybackslash}p{10.4cm}cc@{}}
\toprule
 & Estimate & 95\% interval \\
\midrule
\multicolumn{3}{@{}l}{\textit{Current line through one mapped 1789 district}} \\
\addlinespace[0.15em]
\hangindent=1em\hspace*{1em}Work commuting, census 2021 & 48 & [41, 57] \\
\hangindent=1em\hspace*{1em}Same, zero cells imputed where mobile-phone trips exceed five & 51 & [44, 57] \\
\hangindent=1em\hspace*{1em}Same, without the Huelva--Seville line & 53 & [44, 64] \\
\addlinespace[0.6em]
\multicolumn{3}{@{}l}{\textit{Current line within one 1789 province}} \\
\addlinespace[0.15em]
\hangindent=1em\hspace*{1em}Study commuting, census 2021 & 60 & [47, 76] \\
\hangindent=1em\hspace*{1em}Work commuting, census 2024 & 40 & [34, 47] \\
\hangindent=1em\hspace*{1em}Scheduled intercity bus services & 83 & [54, 127] \\
\addlinespace[0.6em]
\multicolumn{3}{@{}l}{\textit{Different provinces, sharing a health area: times as many trips}} \\
\addlinespace[0.15em]
\hangindent=1em\hspace*{1em}Weekday trips, MITMA 2024 & 2.07 & [1.65, 2.59] \\
\hangindent=1em\hspace*{1em}Work commuting, census 2021 & 1.54 & [1.09, 2.18] \\
\bottomrule
\end{tabular}
\begin{tablenotes}[flushleft]
\footnotesize
\item \textit{Note:} The first six rows give trips across the line for every 100 on one side. The first three concern current provincial lines through one mapped 1789 district, the split of the main text; the next three concern all current provincial lines within one 1789 province, whether or not they follow a 1789 district edge. Census rows: work or study commuting between municipalities from the INE register-based censuses. Imputation row: two commuters assigned to census cells that are zero where the mobile-phone study records more than five weekday trips. Bus row: weekday scheduled services in the regional and national timetables (GTFS) for the zones they cover, a measure of supply, not of passengers. Health rows: multiplier on trips between pairs in different provinces that share a health area, against cross-province pairs that do not; health areas were drawn partly around existing flows, so these rows describe an association. Intervals are dyadic.
\end{tablenotes}
\end{threeparttable}
\end{table}

\FloatBarrier

\clearpage
\subsection*{S5. Italy: line by line}

Table~\ref{tab:tableS5} gives the post-reform change in commuting across each of the 16 new lines, which the main article combines with a random-effects average, and the pre-trend diagnostic for the lines that have two pre-reform censuses. The changes come from one panel of the 1991, 2001 and 2011 censuses with pair, origin-by-year and destination-by-year effects and travel-time bands by year, which also includes three other territorial changes. Each line has one coefficient for its post-reform censuses against the earlier ones: 2001 and 2011 against 1991 for the 1995 lines, and 2011 against 1991 and 2001 for the 2005 and 2009 lines. The average combines the 16 coefficients with a random-effects model that uses each coefficient's own variance. The pre-trend test is estimated inside the parent province on the three censuses and flags a province when its individual 95\% interval for 1991 relative to 2001 excludes 100. The average without Monza e Brianza, and the rows of Table 4 of the main article without flagged provinces, are sensitivity checks.

\begin{table}[!htbp]
\centering
\begin{threeparttable}
\caption{Italy: post-reform change in commuting across each of the 16 new lines, 1991--2011 censuses}
\label{tab:tableS5}
\small
\footnotesize
\setlength{\tabcolsep}{4.5pt}
\renewcommand{\arraystretch}{1.2}
\begin{tabular}{@{}lc>{\centering\arraybackslash}p{1.7cm}>{\centering\arraybackslash}p{2.4cm}>{\centering\arraybackslash}p{1.5cm}c@{}}
\toprule
New province & Operative & Commuters 1991 & Pre-trend & Change, per 100 & 95\% interval \\
\midrule
Monza e Brianza & 2009 & 104,863 & 91 [87, 96] & 111 & [106, 115] \\
Lodi & 1995 & 23,703 & --- & 74 & [59, 93] \\
Prato & 1995 & 19,315 & --- & 111 & [99, 124] \\
Barletta-Andria-Trani & 2009 & 8,306 & 118 [92, 150]$^{a}$\newline 95 [78, 115]$^{b}$ & 88 & [77, 102] \\
Lecco & 1995 & 8,126 & --- & 93 & [85, 102] \\
Biella & 1995 & 6,025 & --- & 86 & [76, 97] \\
Medio Campidano & 2005 & 4,894 & 97 [89, 106] & 85 & [79, 91] \\
Rimini & 1995 & 4,805 & --- & 109 & [102, 116] \\
Fermo & 2009 & 2,946 & 114 [102, 128] & 93 & [86, 100] \\
Verbano-Cusio-Ossola & 1995 & 2,912 & --- & 91 & [82, 101] \\
Carbonia-Iglesias & 2005 & 2,753 & 79 [68, 91] & 112 & [99, 127] \\
Vibo Valentia & 1995 & 2,245 & --- & 70 & [58, 86] \\
Olbia-Tempio & 2005 & 1,265 & 93 [77, 113] & 97 & [86, 110] \\
Crotone & 1995 & 1,111 & --- & 76 & [54, 108] \\
Medio Campidano / Carbonia-Iglesias & 2005 & 364 & no separate diagnostic & 79 & [65, 96] \\
Ogliastra & 2005 & 268 & 66 [49, 89] & 99 & [81, 119] \\
\midrule
Random-effects average, 16 lines &  &  &  & 93.3 & [87.1, 99.8] \\
Same, without Monza e Brianza &  &  &  & 92.1 & [86.3, 98.3] \\
\bottomrule
\end{tabular}
\begin{tablenotes}[flushleft]
\footnotesize
\item \textit{Note:} Change: post-reform work commuting across each new line for every 100 expected from pairs of communes that stayed in one province. Commuters: across the future line in 1991. Pre-trend: commuting across the future line in 1991 relative to 2001, per 100, against same-side pairs in the parent province; the 1995 lines have only one pre-reform census. Barletta-Andria-Trani was formed from parts of Bari and Foggia, and each parent gives one contrast: $^{a}$inside Bari; $^{b}$inside Foggia. Flagged (individual 95\% interval excludes 100): Carbonia-Iglesias, Fermo, Monza e Brianza, Ogliastra. Intervals cluster two-way by origin and destination commune, as in Figure 4. Medio Campidano / Carbonia-Iglesias is the line between two new Sardinian provinces.
\end{tablenotes}
\end{threeparttable}
\end{table}

\FloatBarrier

\clearpage
\subsection*{S6. Functional urban areas}

Table~\ref{tab:tableS6} lists the ten functional urban areas shown in Figure 5(d) of the main article, each estimated on its own pairs, and the pooled fit for each country.

\begin{table}[!htbp]
\centering
\begin{threeparttable}
\caption{Functional urban areas split by a provincial line}
\label{tab:tableS6}
\small

\renewcommand{\arraystretch}{1.2}
\begin{tabular}{>{\raggedright\arraybackslash}p{2.6cm}>{\centering\arraybackslash}p{2.1cm}>{\centering\arraybackslash}p{1.6cm}ccc}
\toprule
Area & Residents outside (\%) & Places outside & Pairs across & per 100 & 95\% interval \\
\midrule
\multicolumn{6}{@{}l}{\textit{Spain}} \\
\addlinespace[0.15em]
\hangindent=1em\hspace*{1em}Madrid & 5.4 & 53 & 11,176 & 78 & [68, 89] \\
\hangindent=1em\hspace*{1em}Barcelona & 2.3 & 10 & 2,715 & 68 & [49, 94] \\
\addlinespace[0.6em]
\multicolumn{6}{@{}l}{\textit{France}} \\
\addlinespace[0.15em]
\hangindent=1em\hspace*{1em}Paris & 83.8 & 674 & 306,924 & 68 & [65, 73] \\
\hangindent=1em\hspace*{1em}Lyon & 21.0 & 123 & 36,726 & 86 & [75, 98] \\
\hangindent=1em\hspace*{1em}Toulouse & 9.3 & 36 & 8,718 & 93 & [79, 108] \\
\hangindent=1em\hspace*{1em}Lille & 8.9 & 27 & 8,054 & 79 & [73, 85] \\
\hangindent=1em\hspace*{1em}Marseille & 6.6 & 23 & 2,690 & 67 & [54, 82] \\
\addlinespace[0.6em]
\multicolumn{6}{@{}l}{\textit{Italy}} \\
\addlinespace[0.15em]
\hangindent=1em\hspace*{1em}Milan & 36.2 & 184 & 65,228 & 65 & [59, 71] \\
\hangindent=1em\hspace*{1em}Naples & 17.5 & 36 & 5,824 & 55 & [44, 68] \\
\hangindent=1em\hspace*{1em}Rome & 4.8 & 63 & 9,080 & 61 & [49, 76] \\
\addlinespace[0.6em]
\multicolumn{6}{@{}l}{\textit{All split areas, one pooled fit per country}} \\
\addlinespace[0.15em]
\hangindent=1em\hspace*{1em}Spain & --- & --- & 14,785 & 74 & [64, 86] \\
\hangindent=1em\hspace*{1em}France & --- & --- & 377,878 & 66 & [63, 70] \\
\hangindent=1em\hspace*{1em}Italy & --- & --- & 82,008 & 59 & [53, 66] \\
\bottomrule
\end{tabular}
\begin{tablenotes}[flushleft]
\footnotesize
\item \textit{Note:} Functional urban areas (Eurostat, 2024 edition), each formed around one or more cities and their commuting zone. Residents outside: share of the area's population living outside the province or \textit{département} with most residents. Places outside: sampled zones or communes outside the province or \textit{département} that holds most of the area's places; areas need at least ten, as in Figure 5(d). Pairs across: directed pairs in the area that cross a provincial line. Each area row is estimated on the pairs inside that area; each pooled row on all pairs inside the country's split areas (67,178, 716,705 and 141,002 directed pairs). Pairs are compared at the same road travel time (Spain, Italy) or straight-line distance (France); Italian rows use the 2011 provinces of the census flows. Intervals are dyadic.
\end{tablenotes}
\end{threeparttable}
\end{table}

\FloatBarrier

\clearpage
\subsection*{S7. Lines that were erased: Denmark and Norway}

Denmark abolished its counties in 2007 and Norway merged most of its counties between 2018 and 2020. Table~\ref{tab:tableS7} asks whether commuting across the lines that disappeared moved closer to commuting within a county. Each change comes from a PPML panel of register commuting with pair, origin-by-year, destination-by-year and travel-time-band-by-year effects, relative to pairs always in the same county or to pairs across a line still in use. Norwegian cohorts are combined with weights by treated pair-years, so the average gives more weight to large links. Norwegian lines merged in 2020 and restored on 1 January 2024 form a separate class and are not in these rows. The comparison is descriptive and does not show whether erasing a line and drawing one work at the same speed.

\begin{table}[!htbp]
\centering
\begin{threeparttable}
\caption{Denmark and Norway: commuting across abolished county lines}
\label{tab:tableS7}
\small

\renewcommand{\arraystretch}{1.2}
\begin{tabular}{@{}lccc@{}}
\toprule
 &  & \multicolumn{2}{c}{95\% CI clustered by} \\
\cmidrule(lr){3-4}
 & Change, per 100 & case & decision \\
\midrule
\multicolumn{4}{@{}l}{\textit{Denmark}} \\
\addlinespace[0.15em]
\hangindent=1em\hspace*{1em}Former county line (abolished 2007) vs same county & 103 & [95, 111] & [91, 115] \\
\hangindent=1em\hspace*{1em}Line still in use vs same county & 100 & [91, 110] & [96, 104] \\
\addlinespace[0.6em]
\multicolumn{4}{@{}l}{\textit{Norway}} \\
\addlinespace[0.15em]
\hangindent=1em\hspace*{1em}Former county line (merged 2018--2020) vs same county & 111 & [109, 114] & [110, 113] \\
\hangindent=1em\hspace*{1em}Former county line vs line still in use & 107 & [103, 112] & [104, 110] \\
\bottomrule
\end{tabular}
\begin{tablenotes}[flushleft]
\footnotesize
\item \textit{Note:} Change in commuting across each kind of line after the reform, relative to the comparator named in each row. Intervals clustered by reform case and, in the last column, by reform decision (t critical values). In the Danish cross-section, commuting across the former county lines was 62 for every 100 within a county in 2004--2006 and 65 in 2024; the Danish register changed in 2007--2008. Panels: Denmark 1993--2024, Norway 2006--2025. In Norway the gap was already narrowing before the reform, so the change depends on how the earlier trend is projected: for the 2020 mergers, projecting the 2006--2025 window without a break at the 2015 register change, the 2025 deviation is 119 with a flat pre-reform level and 98 with a linear trend.
\end{tablenotes}
\end{threeparttable}
\end{table}

\FloatBarrier

\clearpage
\subsection*{S8. Differences between borders}

Table~\ref{tab:tableS8} estimates each border between two neighbouring provinces or \fw{d{\'e}partements} separately and summarises how much the gap varies from one border to another.

\begin{table}[!htbp]
\centering
\begin{threeparttable}
\caption{How much the gap differs from one border to another}
\label{tab:tableS8}
\small

\renewcommand{\arraystretch}{1.2}
\begin{tabular}{@{}>{\raggedright\arraybackslash}p{7.0cm}ccccc@{}}
\toprule
 & Borders & Average & $\tau$ & 95\% prediction & $I^2$ (\%) \\
\midrule
Spain: MITMA trips 2024 & 99 & 54 & 0.46 & [22, 135] & 88 \\
Same, borders with at least 100 pairs and 20 with trips & 85 & 54 & 0.27 & [32, 92] & 78 \\
Spain: INE work commuting 2021 & 92 & 27 & 0.41 & [12, 61] & 85 \\
France: INSEE MOBPRO 2022 & 220 & 49 & 0.37 & [24, 102] & 89 \\
\bottomrule
\end{tabular}
\begin{tablenotes}[flushleft]
\footnotesize
\item \textit{Note:} Each pair of neighbouring provinces (Spain) or \textit{départements} (France) is estimated separately within a shared model, and the estimates are pooled with a random-effects model that uses each border's own sampling variance from the shared fit. Average: the exponential of the estimated mean gap in logs, as trips across the line for every 100 on one side; $\tau$: standard deviation of the border gaps in log points; prediction: the interval for a comparable border under the fitted normal random-effects model; $I^2$: share of the variation between borders that is not sampling noise. Borders enter when they have at least 20 crossing pairs, five with trips and a standard error of at most 2 in logs; the three main rows keep 99 of 111, 92 of 111 and 220 of 236 candidate neighbouring borders. The spread narrows when borders with few pairs are dropped (second row).
\end{tablenotes}
\end{threeparttable}
\end{table}

\FloatBarrier

\clearpage
\subsection*{S9. Data sources and software}

Every input is public. The replication package holds the code, the derived road travel-time matrices and a manifest with the address, date and checksum of each downloaded file; source files are not redistributed.

\textbf{Spain.} Trips: Ministry of Transport, \textit{Estudio de movilidad con Big Data}, municipal trip matrices for 2024 (\url{https://movilidad-opendata.mitma.es/estudios_basicos/}), with the ministry's zoning of municipal zones. Census commuting: National Statistics Institute (INE), anonymised 2021 census matrices of work and study commuting (\url{https://www.ine.es/metodologia/t20/matriz_ocu_anonim.xlsb} and \url{https://www.ine.es/metodologia/t20/matriz_est_anonim.xlsx}); small cells are suppressed by INE. Historical districts: \textit{Nomencl{\'a}tor de Floridablanca}, Servicio de Cartograf{\'i}a, Universidad Aut{\'o}noma de Madrid (CC BY-SA 4.0), and the decree of 27 January 1822. Health areas: AtlasVPM archive on Zenodo (\url{https://zenodo.org/communities/atlasvpm/}, CC BY-SA 4.0). Intercity buses: archived GTFS feeds from the Mobility Database, under each operator's terms; the schedule snapshot postdates the 2024 trips.

\textbf{France.} Commuting: INSEE, 2022 census mobility file \textit{MOBPRO} (\url{https://www.insee.fr/fr/statistiques/8582949}), mainland communes without Corsica. 1789 \fw{bailliages} and \fw{g{\'e}n{\'e}ralit{\'e}s}: Gay, Gobbi and Go{\~n}i, version 2.0 (\url{https://doi.org/10.7910/DVN/T8UXHK}, CC BY 4.0). 1790 \fw{d{\'e}partements}: Chambru, version 4 (\url{https://doi.org/10.7910/DVN/HJISNR}, CC BY-NC-SA 4.0). Commune centres: geo.api.gouv.fr.

\textbf{Italy.} Commuting: ISTAT commuting matrices of the 1991, 2001 and 2011 censuses (\url{https://www.istat.it/non-categorizzato/matrici-del-pendolarismo/}), harmonised to constant commune boundaries with ISTAT's code changes. The 2021 matrix is estimated by ISTAT with a small-area model anchored to 2011, so it is not used: the measured Italian outcomes end in 2011. Travel times: ISTAT road matrices built on the TomTom Multinet 2020.1 network between the census tracts of the town halls, in traffic-adjusted minutes (\url{https://www.istat.it/notizia/matrici-di-contiguita-distanza-e-pendolarismo/}, technical note of May 2023); pairs without a time take 1.45 minutes per straight-line kilometre.

\textbf{Road travel times in Spain and France.} Car times are computed on OpenStreetMap (\textcopyright{} OpenStreetMap contributors, ODbL): the Spanish extract of 23 November 2026 from openstreetmap.fr and the French extract of 24 November 2026 from Geofabrik. The car network keeps 13 drivable road classes, honours access and one-way rules and keeps the largest strongly connected component. Speeds start from the posted limit or the national default for each road class and are scaled by effective-speed factors calibrated to the OSRM car profile. Origins are population-weighted zone centres in Spain and the official commune centres in France, each snapped to the nearest accessible road node, and times come from a bounded shortest-path search. The code (pyosmium 4.3.2 and a C++ router) is in the replication package.

\textbf{Functional urban areas.} Eurostat, table of local administrative units 2024 with functional urban area codes. The maps of Figure 5 join municipalities into functional areas and provinces using municipal boundaries from IGN (BDLJE 2022, CC BY 4.0), geo.api.gouv.fr (commune contours, Licence Ouverte 2.0) and ISTAT (communes of 1 January 2025, CC BY 4.0). The 2024 areas are delineated from 2021 census commuting.

\textbf{Denmark and Norway.} Statistics Denmark, Statbank tables PENDAB1 (1993--2006), PENDAB11 (2006--2011) and PEND100 (2008--2024), with the official correspondence of the 2007 municipal reform. Statistics Norway, table 03321 (2000--2025), with municipality code changes from SSB Klass. Municipal centroids from GISCO LAU 2019 (\textcopyright{} EuroGeographics for the administrative boundaries).

\textbf{Software.} Python 3.12 with pyfixest 0.70.0 (The PyFixest Authors, 2025) for the PPML models; exact versions of every package are in the replication package.

\end{document}